\documentclass[bimj,fleqn]{w-art}
\usepackage{times}
\usepackage{w-thm}
\usepackage[authoryear]{natbib}
\usepackage{color, soul, threeparttable, multirow, multicol, setspace,amsthm,amsmath}
\usepackage{bbm, tikz, booktabs, colortbl, dcolumn, float, enumerate, enumitem, booktabs, makecell}
\usepackage{xr}
\usepackage{tikz}
\usetikzlibrary{arrows.meta}
\usetikzlibrary{positioning}
\usetikzlibrary{shapes.misc}
\usetikzlibrary{calc}
\usepackage{xr-hyper}
\usepackage{hyperref}
\usepackage{listings}
\usepackage{xcolor}
\usepackage{graphicx}           % general graphics support
\usepackage{booktabs}           % nicer tables (if you use them)
\theoremstyle{plain}

\theoremstyle{definition}

\usepackage[]{graphicx}
\chardef\bslash=`\\ % p. 424, TeXbook

\makeatletter
\let\preprint@headings\ps@headings
\def\ps@headings{\preprint@headings
  \def\@oddhead{\hfil\thepage}
  \let\@oddfoot\@empty\let\@evenfoot\@empty}
\def\ps@firstpage{\ps@empty
  \def\@oddhead{\hfil\thepage}
  \let\@evenhead\@oddhead}
\makeatother
\copyrightinfo{2026}{}

\begin{document}
\pagestyle{headings}
%\DOIsuffix{bimj.DOIsuffix}
\DOIsuffix{bimj.200100000}
\Volume{XXXX}
\Issue{XXXX}
\Year{2026}
\pagespan{1}{}

\title[Uncertainty in win ratio]{Uncertain about uncertainty? The use of propensity score weights in win ratio estimation}
%\title[Uncertainty in win ratio]{Uncertain about uncertainty? Handling propensity score weights in win ratio estimation}
%\title[Uncertainty in win statistics]{Uncertain about uncertainty: should we account for the uncertainty in the propensity score weights when it comes to the  win ratio?}
%title[Win statistics and weights]{Worth the weights: win statistics and propensity scores weights}
%% Information for the first author.
\author[Y. Liu]{Yixuan Liu\inst{1}}
%%%%    Information for the second author
\author[R. A. Matsouaka ]{Roland A. Matsouaka \footnote{$ ~~$ Corresponding author: {\sf{e-mail: roland.matsouaka@duke.edu}} %, Phone: +00-999-999-999, Fax: +00-999-999-999
}\inst{,1,2}} 
\address[\inst{1}]{Department of Biostatistics and Bioinformatics, Duke University%{\it(please include the department and the postal address)}
}
\address[\inst{2}]{Duke Clinical Research Institute, Duke University%{\it{(please include the department and the postal address)}}
}

% %%%%    Information for the third author
% \author[]{Third Author\inst{2} {\small\it (please provide full author names. Middle names should be indicated by initials only, i.e. Henry J. James)}}
%%%%    \dedicatory{This is a dedicatory.}
\Receiveddate{} \Reviseddate{} \Accepteddate{} 

\begin{abstract}
Propensity-score weighting can be used to adjust win statistics for baseline covariate imbalance, but it remains unclear whether uncertainty from estimating the propensity score needs to be incorporated into variance estimation. Therefore, we compared formula-based inference with either fixed propensity scores estimated in the original sample or re-estimated them within each resample, under ATE, overlap, and ATT weighting. Simulations considered pooled and within-treatment-group resampling, proportional- and nonproportional-hazards scenarios, varying censoring rates, and a broad sample-size range. Under pooled resampling, Type I error remained close to the nominal 5\% level. Formula-based and fixed-PS bootstrap standard errors were generally similar, whereas re-estimating the propensity score usually produced slightly smaller standard errors but was not always superior to others. In UDCA application, endpoints had a larger effect than propensity-score re-estimation, while in ACTG175, the fixed- and re-estimated-PS perturbation standard errors were nearly identical. Overall, the impact of propensity-score re-estimation on weighted win-statistic inference was limited and depended on settings, and should be considered together with sample size, resampling design, and endpoint structure.
\end{abstract}

%% maketitle must follow the abstract.
\maketitle                   % Produces the title.

%% If there is not enough space inside the running head
%% for all authors including the title you may provide
%% the leftmark in one of the following three forms:

%% \renewcommand{\leftmark}
%% {First Author: A Short Title}

%% \renewcommand{\leftmark}
%% {First Author and Second Author: A Short Title}

%% \renewcommand{\leftmark}
%% {First Author et al.: A Short Title}

%% \tableofcontents  % Produces the table of contents.

\section{Introduction}

Win statistics provide a clinically interpretable framework for comparing treatments when outcomes are naturally prioritized. Rather than combining composite endpoints into a single time-to-first-event, the win ratio compares patients between treatment groups according to a prespecified hierarchy of outcomes, allowing more clinically important events, such as death, to determine the comparison first. This approach has been increasingly used in clinical analyses \citep{redfors2020win}, and statistical methodology for win statistics continues to develop, including extensions for robust inference and alternative weighting strategies \citep{matsouaka2022robust,rejuan2026improving}.

A limitation of the conventional win-ratio analysis is the lack of adjustment for covariates, especially for variables that are prognostic for the hierarchical endpoints. Although stratification can adjust for a small number of baseline factors, it becomes more difficult as the number of covariates grows. In most data analyses, covariate adjustment is used to improve the efficiency of treatment-effect estimation in randomized trials
\citep{morris2022planning,van2024covariate,gao2024does, williamson2014variance}. Propensity-score weighting provides a flexible alternative by summarizing multiple baseline covariates through the probability of treatment assignment. Wang et al. proposed propensity-score-weighted win-ratio estimators and corresponding variance estimators, showing that weighting can reduce baseline imbalance while retaining the pairwise interpretation of the win statistic \citep{wang2025adjusted}. 
However, they did not account for the uncertainty associated with the estimation of the propensity scores.

While propensity scores are known in randomized clinical trials, the use of propensity score methods can improve variance estimation \cite{shen2014inverse}.
Indeed, since the propensity score of each participant was estimated from a logistic regression model on the same observed data used to calculate the weighted win statistic, an important question arises: should we account for the estimation of the propensity scores? In the paper by Wang et al. \citep{wang2025adjusted}, the variance estimators are evaluated after substituting the estimated propensity-score weights, which are then treated as fixed.  However, this may induce uncertainty in the outcome comparison due to the estimated weights, as it may not fully represent the overall sampling variation associated with fitting the propensity-score model itself. Moreover, because the propensity score and the weighted treatment effect are estimated from the same observations, their estimation errors may be correlated. Consequently, accounting for propensity-score estimation need not simply add variability and may change both the variance and covariance components of the estimator \cite{lok2024estimating}. Thus, accounting for propensity-score estimation can change both the variance and covariance components of the estimator. 

Previous work on propensity-score-weighted estimators has shown that the performance of analytic and bootstrap variance estimators can depend on the weighting method and sample size \citep{austin2022bootstrap}. More broadly, the choice among analytic and resampling-based variance estimators can also affect inference in survival analyses \citep{limozin2025inference}. However, whether these considerations can materially affect inference for propensity-score- weighted win statistics remains unclear. Finally, in small sample sizes, adjusting for covariates may not improve efficiency, inflate the type I error rate, or result in poor coverage probability, especially when using asymptotic variance estimators  \citep{kahan2014risks,tackney2023comparison}. 

Bootstrap resampling is a useful approach for investigating this question. In this paper, we evaluated two specific bootstrap resampling procedures. In one,  we first estimate the propensity score once in the original sample and derive the weights. Then, we resample with repetition, while retaining the weights throughout all bootstrap samples. In the alternative bootstrap, we first resample with repetition, then estimate the propensity-score model and calculate weights within every bootstrap sample. In practice, the design should concern how subjects are resampled. Subjects may be drawn from the entire observed sample, allowing treatment-group sizes to vary across bootstrap replicates, or they may be resampled separately within treatment groups, preserving
the observed group sizes. Related resampling strategies that condition on treatment groups have also been considered for treatment-effect estimation \citep{li2023treatment}. Therefore, in addition, we also considered the within-group versus pooled sampling (i.e., based on the entire sample), especially under small sample sizes. 

%In addition, to preserve the original study design and the number of patients within each treatment group, we also consider the within-group resampling, i.e., instead sampling the entire cohort, we sample treated and control participants separately. Subjects may be drawn from the entire observed sample, allowing treatment-group sizes to vary across bootstrap replicates, or they may be resampled separately within treatment groups, preserving

In this study, we systematically evaluate variance estimation for propensity-score-weighted win statistics, comparing formula-based inference with resampling procedures that either fix or re-estimate the propensity score using three specific propensity score weighting methods, i.e., ATE, overlap, and ATT weightings. Also, we investigate both pooled and within-treatment-group resampling and examine them through simulations spanning null, proportional-hazards, and non-proportional-hazards settings, multiple censoring rates, and a broad range of sample sizes. Finally, we applied the analysis approaches using the UDCA data and the ACTG175 trial. The central objective is to determine when the uncertainty related to propensity-score estimation affects inference for weighted win statistics,  and whether treating the estimated propensity scores as fixed is adequate.

\section{Notation and definitions}
\subsection{Weighted win ratio}\label{sec:wgted_wr_definition}
Let $Z$ the indicator of treatment, where $Z=1$ represents the treatment group and $Z=0$ the control group and $\mathbf{X}=(X_1, \dots, X_p)'$ a collection of $p$ baseline covariates, with $p>0$. Suppose we want to compare both the treatment and control groups based on $H$ hierarchical endpoints $\mathbf{Y}=(Y_1, Y_2, \dots, Y_H)$, ranked by severity or clinical importance. If $Y_h$ is a time-to-event endpoint, $Y_h = \min (T_h, C_h)$, $h\in \{1,\dots, H\},$ where $T_h$ is the event time and $C_h$ is the censoring variable. Let $n_t$ and $n_c$ denote, respectively, the number of patients in the treatment and control groups.

We consider the generalized pairwise comparisons (GPC) framework to evaluate the two treatments by comparing each participant in one group to every participant in the other group through their hierarchical endpoints \citep{pocock2012win,gregson2025hierarchical,bernier2026does}.  The GPC compare $n_t\times n_c$ pairs of patients hierarchically, following successive layers of the $H$ multiple endpoints.   
    For each pair, $(Y_1^t, Y_1^c)$ is evaluated first. The patient with the better outcome is declared a "winner" (and the other patient a "loser").   If a win cannot be determined, the pair is considered a tie and then compared on $(Y_2^t, Y_2^c)$. This process continues on subsequent endpoints  $(Y_h^t, Y_h^c)$, $h\geq2$, until there is a win or we reach  $(Y_H^t, Y_H^c)$ without a winner, in which case the pair is declared a tie. 
    
    For a time-to-event endpoint, $Y_h = \min (T_h, C_h)$, $h\in \{1,\dots, H\},$ a treated-control pair is comparable only if both event times $(T_h^t, T_h^c)$ are observed or if the event time  $T_h$ of one patient is observed before the other patient is censored. However, if both patients are censored or censoring $C_h$ occurs in one patient before the event time of the other patient is observed, the pair is considered a tie. 
    %Finally, the total numbers of wins $N_w$, losses $N_w$, and ties $N_t$ in the treatment group is calculated.  
    
    Define the win kernel function $K_{ij}=\displaystyle {w_iw_j}K(\mathbf{Y}_i^t, \mathbf{Y}_j^c)$ such that   $K(\mathbf{Y}_i^t, \mathbf{Y}_j^c)=1$ if the treated patient $i$ wins over the control patient $j$ and $K_{ij}=0$ otherwise, with $w_i$ and $w_j$  are their respective weights. Similarly, define the loss kernel function $L_{ij}=w_iw_jL(\mathbf{Y}_i^t, \mathbf{Y}_j^c)$ where $L(\mathbf{Y}_i^t, \mathbf{Y}_j^c)=1$ if patient $i$ losses over patient $j$ and $L_{ij}=0$ otherwise. The weighted proportions of wins $P_W$, losses $P_L$, and ties $P_T$ are estimated by  $$\widehat P_W= \displaystyle\frac{1}{N_tN_c}\displaystyle\sum^{n_t}_{i=1}\sum^{n_c}_{j=1}K_{ij}, ~~\widehat P_L = \displaystyle\frac{1}{N_tN_c}\displaystyle\sum^{n_t}_{i=1}\sum^{n_c}_{j=1}L_{ij},~~~\text{ and }  ~~~\widehat P_T = 1- \widehat P_W -\widehat P_L$$    
    where $N_t=\displaystyle\sum^{n_t}_{i=1}w_i$ and $N_c=\displaystyle\sum^{n_c}_{j=1}w_j$. The weighted win ratio $\text{WR}= P_W/P_L$ is estimated by 
    \begin{align}\label{eq:wr_estimation}
    \widehat \text{WR}  =  \widehat P_W\big/\widehat P_L
    \end{align}    
    
    When $w_i=w_j=1$, the weighted win ratio $\widehat \text{WR}$ reduces to the standard (i.e., unweighted) win ratio. In addition, given $N = n_t + n_c$, the random variable $(N_t, N_c)$ follows a trinomial distribution $\text{Tri}(n_t\times n_c; P_W, P_L),$ with $P_W+P_L+P_T=1$.     
    We present additional weights in the next section. 

    \subsection{Propensity score weights}
    
    Covariate adjustment for the win ratio has been estimated using propensity score  (PS) weighting \citep{wang2025adjusted}. The propensity score $e(\mathbf{X})=P(Z=1|\mathbf{X})$ is the probability to receiving the treatment, given the vector of baseline covariates $\mathbf{X}$. It is often estimated as $\widehat{e(\mathbf{X})}=e(\mathbf{X}, \widehat\alpha)=\{1+\exp(-\mathbf{X}'\widehat \alpha\}^{-1}$, using a logistic regression model where $\widehat \alpha$ is a consistent estimator of the regression coefficient vector $\alpha$.
    
    For this paper, we will consider three specific PS weights: the average treatment effect (ATE) weights, the average treatment effect on the treated (ATT) weights, and the the overlap weights (OW). For treated and control subjects, the weights are
    \[
\begin{array}{lll}
\text{ATE:}
&
w_i^{\mathrm{ATE}}=1/e_i,
&
w_j^{\mathrm{ATE}}=1/(1-e_j),
\\[4pt]

\text{OW:}
&
w_i^{\mathrm{OW}}=1-e_i,
&
w_j^{\mathrm{OW}}=e_j,
\\[4pt]

\text{ATT:}
&
w_i^{\mathrm{ATT}}=1,
&
w_j^{\mathrm{ATT}}=e_j/(1-e_j).
\end{array}
\]
where $e_\nu = e(\mathbf{X}_\nu)$, for $\nu = i$ or $j,$ to simplify notation.
   % These weights $(w_i, w_j)$ are defined as $\left(e(\mathbf{x}_i)^{-1}, \{1-e(\mathbf{x}_j)\}^{-1}\right)$ for ATE, $\left(1, e(\mathbf{x}_j)\{1-e(\mathbf{x}_j)\}^{-1}\right)$ for ATT, and as $\left(1-e(\mathbf{x}_i), e(\mathbf{x}_j)\right)$ for OW.
    %For ATE weights, $(w_i, w_j)=\left(e(\mathbf{x}_i)^{-1}, e(\mathbf{x_j})^{-1}\right)+ \frac{1-z}{1-e(\mathbf{x})}\rig$\left(e(\mathbf{x}_i)^{-1}, \{1-e(\mathbf{x}_j)\}^{-1}\right)$ht)g({e(\mathbf{x}))$, where $z=\{0. 1\}$ the function These weights are indicated in Table \ref{tab:weights_definition}.
\section{Variance estimation}

\subsection{Uncertainty of the win ratio}

If we ignore the uncertainty inherent to the estimation of the subject-specific weights $w_i$ and $w_j$, inference on the win ratio can be conducted on 
$\widehat{\theta}
=
\log(\widehat{\mathrm{WR}})$ first and then on  $\widehat{\mathrm{WR}}$ by exponentiation.

Following the weighted win-ratio formulation of \cite{wang2025adjusted}, the large-sample variance of $\widehat \theta=\log(\widehat{\mathrm{WR}})$ is given by

\begin{equation}
\widehat{\operatorname{Var}}
(\widehat{\theta})
=
\frac{
\widehat{\operatorname{Var}}(\widehat{P}_{W})
}{
\widehat{P}_{W}^{\,2}
}
+
\frac{
\widehat{\operatorname{Var}}(\widehat{P}_{L})
}{
\widehat{P}_{L}^{\,2}
}
-
2
\frac{
\widehat{\operatorname{Cov}}
(\widehat{P}_{W},\widehat{P}_{L})
}{
\widehat{P}_{W}\widehat{P}_{L}
}
\label{eq:wr_formula_variance}
\end{equation}
% The corresponding formula-based standard error is
% \[
% \widehat{\mathrm{SE}}_{F}
% =
% \left\{
% \widehat{\operatorname{Var}}
% (\widehat{\theta})
% \right\}^{1/2}.
% \]
where $\widehat{\operatorname{Var}}(\widehat{P}_{W}),$ $\widehat{\operatorname{Var}}(\widehat{P}_{L})$, and $\widehat{\operatorname{Cov}}(\widehat{P}_{W}, \widehat{P}_{L})$ are given in Appendix
\ref{App.sec:variance_formula}

% \begin{eqnarray*}
%     \widehat{\operatorname{Var}}(\widehat{P}_{W})=\frac{1}{N_t^2N_c(N_c-1)}\displaystyle\sum^{n_t}_{i=1}\sum^{n_c}_{j=1}\sum^{n_c}_{\substack{
% j'=1 \\
% j'\neq j
% }} \left[K_{ij}-\widehat{P}_{W}\right]\left[K_{ij'}-\widehat{P}_{W}\right] \nonumber\\+ \frac{1}{N_t(N_t-1)N_c^2}\displaystyle\sum^{n_t}_{i=1}\sum^{n_c}_{j=1}\sum^{n_c}_{\substack{
% i'=1 \\
% i'\neq i
% }} \left[K_{ij}-\widehat{P}_{W}\right]\left[K_{i'j}-\widehat{P}_{W}\right]\\
% \widehat{\operatorname{Var}}(\widehat{P}_{L})=\frac{1}{N_t^2N_c(N_c-1)}\displaystyle\sum^{n_t}_{i=1}\sum^{n_c}_{j=1}\sum^{n_c}_{\substack{
% j'=1 \\
% j'\neq j
% }} \left[L_{ij}-\widehat{P}_{L}\right]\left[L_{ij'}-\widehat{P}_{L}\right] \nonumber\\+ \frac{1}{N_t(N_t-1)N_c^2}\displaystyle\sum^{n_t}_{i=1}\sum^{n_c}_{j=1}\sum^{n_c}_{\substack{
% i'=1 \\
% i'\neq i
% }} \left[L_{ij}-\widehat{P}_{L}\right]\left[L_{i'j}-\widehat{P}_{L}\right]\\
% \widehat{\operatorname{Cov}}(\widehat{P}_{W}, \widehat{P}_{L})=\frac{1}{N_t^2N_c(N_c-1)}\displaystyle\sum^{n_t}_{i=1}\sum^{n_c}_{j=1}\sum^{n_c}_{\substack{
% j'=1 \\
% j'\neq j
% }} \left[K_{ij}-\widehat{P}_{W}\right]\left[L_{ij'}-\widehat{P}_{L}\right] \nonumber\\+ \frac{1}{N_t(N_t-1)N_c^2}\displaystyle\sum^{n_t}_{i=1}\sum^{n_c}_{j=1}\sum^{n_c}_{\substack{
% i'=1 \\
% i'\neq i
% }} \left[K_{ij}-\widehat{P}_{W}\right]\left[L_{i'j}-\widehat{P}_{L}\right]
% \end{eqnarray*}
Under the null hypothesis of no treatment difference, we replace $\widehat{P}_{W}$ and  $\widehat{P}_{L}$ in the above formulas by the pooled proportion $\widehat{P}_\text{pool} = (\widehat{P}_{W} + \widehat{P}_{L})/2$.

% For propensity-score weighting, let
% \[
% e_i
% =
% P(Z_i=1\mid \mathbf X_i)
% \]
% denote the propensity score. We considered three weighting procedures. For treated and control subjects, the weights were

% \[
% \begin{array}{lll}
% \text{ATE:}
% &
% w_i^{\mathrm{ATE}}=1/e_i,
% &
% w_j^{\mathrm{ATE}}=1/(1-e_j),
% \\[4pt]

% \text{OW:}
% &
% w_i^{\mathrm{OW}}=1-e_i,
% &
% w_j^{\mathrm{OW}}=e_j,
% \\[4pt]

% \text{ATT:}
% &
% w_i^{\mathrm{ATT}}=1,
% &
% w_j^{\mathrm{ATT}}=e_j/(1-e_j).
% \end{array}
% \]

\subsection{The impact of the propensity score estimation}
In practice, the weights are estimated from data, which may introduce an additional source of variability. Therefore, whether this additional source can affect inference for the weighted win ratio is the primary question that considered in this study. 
Indeed, since
$
e(\mathbf X_i;\alpha)
=
P(Z_i=1\mid\mathbf X_i;\alpha)
$
denote a parametric propensity-score model with parameter $\alpha$, and $\widehat{\alpha}$ denote its estimate, then 
$
\widehat{\theta}
=
\widehat{\theta}(\widehat{\alpha})
=
\log
\left\{
\widehat{\mathrm{WR}}(\widehat{\alpha})
\right\}.
$
If the estimated propensity scores are considered fixed, the uncertainty related to the weights $w_i(\widehat{\alpha})$ is just ignored and thus not evaluated properly. In this procedure, the original-sample propensity scores are retained throughout resampling.

More generally, estimating the propensity-score parameter may affect the sampling variability of the weighted win statistic. Because the propensity score and the weighted win statistic are estimated from the same observations, the corresponding estimation errors need not be independent. Consequently, accounting for propensity-score estimation does not simply add a positive variance component; under appropriate conditions, estimating a nuisance parameter can even reduce the asymptotic variance of the estimator of interest \citep{lok2024estimating}.

To evaluate its importance, we compared three inferential procedures: formula-based, fixed-PS bootstrap resampling, and reestimated-PS bootstrap resampling. The formula-based inference evaluates the analytic variance formula using propensity scores estimated from the original sample and treats the weights as fixed. The fixed-PS bootstrap resampling keeps the original-sample propensity scores throughout the resampling process, while the re-estimated-PS bootstrap resampling refits the propensity-score model and recalculates the PS weights within each bootstrap-sample replicate.

\section{Simulation study}
\subsection{Simulation setup}
In most applications of the PS-weighted win ratio, the estimated propensity scores are used through the variance formula \eqref{eq:wr_formula_variance} as if they were fixed and known. We conducted a simulation study to evaluate the adequacy of such analytic inference of PS-weighted win ratio (using the \texttt{WINS} package). Specifically, we investigated whether the formula-based standard error (FSE), based on \eqref{eq:wr_formula_variance},  adequately represents the sampling variability of PS-weighted win statistics. For this purpose, we assessed whether standard bootstrap with fixed PS weights or re-estimating the PS weights within each bootstrap sample can significantly improve the results. These procedures were evaluated under pooled- and within-treatment-group resampling as well as under small and moderate sample sizes. For completeness, we also included estimations of the standard win ratio, i.e., without PS weights (labeled "unadjusted"). 

\subsection{Data generating process}

All simulated datasets were generated under a covariate-heterogeneous model, following the data-generating process of \cite{wang2025adjusted}. Three independent standard-normal covariates were generated, with $X_1$ affecting treatment assignment only, $X_2$ affecting both treatment and event time, and $X_3$ affecting event time only. %Thus, $X_2$ acted as the confounder. 
Treatment assignment $Z$, treatment-specific Weibull event times $T$, and the observed survival outcome $Y$ were generated according to Table~\ref{tab:data_generation}. Exponential censoring times $C$ were generated using a dataset-specific calibration parameter $\gamma$ chosen so that the average theoretical censoring probability matched the prespecified target. 

\begin{table}[!ht]
\centering
\caption{Summary of the data generating process.}
\label{tab:data_generation}
\small
%\begin{tabular}{p{0.22\textwidth}p{0.43\textwidth}p{0.28\textwidth}}
\begin{tabular}{p{0.35\textwidth}p{0.60\textwidth}%p{0.28\textwidth}
}
\toprule
DGP component &
Specification %&
%Role or interpretation 
\\
\midrule

Baseline covariates &
$X_1,X_2,X_3 \overset{\mathrm{iid}}{\sim} N(0,1)$ %&
% $X_1$ affected treatment only; $X_2$ affected treatment and outcome;
% $X_3$ affected outcome only. \\
\\
Treatment assignment &
$Z_i\sim\mathrm{Bernoulli}(e_i)$, where
$\mathrm{logit}(e_i)=\log(0.88)X_{i1}+\log(1.11)X_{i2}$ % &
% The marginal treatment probability was 0.5. \\
\\
Outcome linear predictor &
$\eta_i=\log(1.11)X_{i2}+\log(1.34)X_{i3}$ %&
%Covariates acted multiplicatively on the individual Weibull scale. \\
\\
Event time &
$T_i\sim\mathrm{Weibull}(k_{Z_i},\lambda_i)$, where
$\lambda_i=\lambda_{Z_i}\exp(\eta_i)$ %&
% Treatment determined the baseline Weibull parameters, and covariates
% modified the scale. \\
\\
Censoring time &
$C_i\sim\mathrm{Exponential}(\gamma/\lambda_i)$ %&
% $\gamma$ was numerically calibrated so that the average theoretical
% censoring probability matched the target. \\
\\
Observed outcome &
$Y_i=\min(T_i,C_i)$, ~\text{ with }
$\Delta_i=I(T_i\le C_i)$ ~\text{ the event indicator} %&
% $\Delta_i=1$ indicated an observed event and $\Delta_i=0$ indicated
% censoring. 
\\

\bottomrule
\end{tabular}
\end{table}

\subsubsection{Monte Carlo simulation settings}
Table \ref{tab:mc_design} present the Monte Carlo (MC) simulation settings for the proposed study.  For each setting, we generated $M=1000$ data replicates and, within each data replicate, used either $B=500$ or 1000 bootstrap replicates, as specified. In all experiments, the fixed- and re-estimated-propensity-score bootstrap procedures used identical bootstrap indices within each dataset, the Weibull parameters $(\lambda_A,k_A;\lambda_B,k_B)$ were $(11,1;11,1)$ under scenario S1, $(11,1;7,1)$ under scenario S2, and $(11,1;6,0.5)$ under scenario S3. Thus, S1 represented the null setting (i.e., no treatment difference), S2 a proportional-hazards alternative, and S3 a nonproportional-hazards alternative. Finally, we also target different censoring proportions, i.e., 0\%, 25\%, 50\%, and 75\%.

The pooled-pooled experiment examined empirical power across all scenarios; we resampled with repetition across $N=400$ observations, which allows the sizes of the treatment and control groups to vary across bootstrap samples. 
The main within-treatment-group experiment used the same sample-size grid $N=\{100, \dots, 1000\}$ under Scenarios S2 and S3 as indicated in Table \ref{tab:mc_design}. For this experiment, treated and control subjects were resampled separately, so the treatment-group sizes observed in the original dataset were preserved in every bootstrap sample.

Finally, the small-sample extension included Scenarios S1--S3 and was restricted to within-treatment-group resampling. This experiment was designed to assess inferential validity and standard-error behavior when both the propensity-score model and the weighted estimator were estimated from very limited data, a setting in which propensity-score-weighted inference can be particularly unstable \citep{raad2020evaluation}.

\begin{table*}[!ht]
\centering
\caption{Summary of the Monte Carlo simulation designs.}
\label{tab:mc_design}
\small
\setlength{\tabcolsep}{3 pt}
\renewcommand{\arraystretch}{1.12}

\resizebox{\textwidth}{!}{%
\begin{tabular}{
p{3.7cm}
p{3cm}
c
p{2.8cm}
p{2.5cm}
c
c
c
c
}
\toprule
Experiment &
Bootstrap resampling &
Scenarios &
Total sample size &
Censoring &
Replicates per setting &
Bootstrap replicates\\
\midrule

Primary pooled &
Full-sample &
S1--S3 &
$N=n_t+n_c=400$ &
$0\%,25\%,50\%,75\%$ &
1,000 &
1,000\\

Main within-treatment-group  &
Separate, within groups &
S2--S3 &
$N=100,\ldots,1000$ &
$0\%,25\%,50\%,75\%$ &
500 &
500\\

Small-sample extension &
Separate,  within groups &
S1--S3 &
$N\in\{10,30,40,50\}$ &
$0\%$ &
500 &
500\\

\bottomrule
\end{tabular}%
}

\vspace{0.5em}
\begin{minipage}{0.98\textwidth}
\scriptsize
%\textit{Notes:}
The primary pooled experiment was used to evaluate Type I error, power, and standard-error calibration. The pooled and within-treatment-group sample-size experiments were used to examine power across sample sizes. The small-sample extension emphasized numerical validity, standard-error calibration, Type I error, and power. Within each outer dataset, the fixed- and re-estimated-propensity-score bootstrap procedures used the same resampling indices.
\end{minipage}
\end{table*}

\subsubsection{Performance measures}
For each setting, we reported the median sum of absolute standardized mean differences (SSMD), the median win ratio, the empirical standard error (ESE) of the log win ratio, the mean formula-based standard error using equation \eqref{eq:wr_formula_variance}, and the median bootstrap standard errors from the fixed- and re-estimated-PS procedures. Under scenario S1, we report the unconditional rejection proportion estimated Type I error and the estimated power under scenarios S2 and S3.

For a fixed simulation setting and estimator, let
\[
\widehat{\theta}_m
=
\log\left(\widehat{\mathrm{WR}}_m\right),
\qquad
m=1,\ldots,M,
\]
denote the log-win-ratio estimate from the outer Monte Carlo dataset $m$. Let $\mathcal{V}_{\theta}$ denote the set of datasets with finite point estimates and let $M_{\theta}=|\mathcal{V}_{\theta}|$.

The empirical standard error was calculated as
\begin{equation}
\widehat{\mathrm{ESE}}
=
\left[
\frac{1}{M_{\theta}-1}
\sum_{m\in\mathcal{V}_{\theta}}
\left(
\widehat{\theta}_m-\overline{\theta}
\right)^2
\right]^{1/2},
\qquad
\overline{\theta}
=
\frac{1}{M_{\theta}}
\sum_{m\in\mathcal{V}_{\theta}}
\widehat{\theta}_m.
\label{eq:ese}
\end{equation}

Let $s_m^F$ denote the formula-based standard error from dataset $m$, and let $\mathcal{V}_F$ denote the set of datasets with valid formula-based standard errors. The average formula-based
standard error was
\begin{equation}
\overline{\mathrm{SE}}_F
=
\frac{1}{|\mathcal{V}_F|}
\sum_{m\in\mathcal{V}_F}
s_m^F.
\label{eq:formula_se}
\end{equation}

For the bootstrap procedure
$q\in\{\mathrm{FB},\mathrm{BR}\}$, let $\widehat{\theta}_{mb}^{*(q)}$ denote the log-win-ratio estimate from valid bootstrap replicate $b$ in dataset $m$, and let $R_{mq}$ be the number of valid bootstrap replicates. The bootstrap standard error was estimated as
\begin{equation}
s_m^{B,q}
=
\left[
\frac{1}{R_{mq}-1}
\sum_{b=1}^{R_{mq}}
\left\{
\widehat{\theta}_{mb}^{*(q)}
-
\overline{\theta}_m^{*(q)}
\right\}^{2}
\right]^{1/2},
\qquad
\overline{\theta}_m^{*(q)}
=
\frac{1}{R_{mq}}
\sum_{b=1}^{R_{mq}}
\widehat{\theta}_{mb}^{*(q)}.
\label{eq:dataset_boot_se}
\end{equation}

Let $\mathcal{V}_q$ denote the set of datasets with valid bootstrap standard errors under procedure $q$. The average bootstrap standard error was calculated across
datasets with valid bootstrap standard errors using
\begin{equation}
\overline{\mathrm{SE}}_{B,q}
=
\frac{1}{|\mathcal{V}_q|}
\sum_{m\in\mathcal{V}_q}
s_m^{B,q},
\qquad
q\in\{\mathrm{FB},\mathrm{BR}\}.
\label{eq:average_boot_se}
\end{equation}

Standard-error calibration was assessed by comparing
$\overline{\mathrm{SE}}_F$,
$\overline{\mathrm{SE}}_{B,\mathrm{FB}}$, and
$\overline{\mathrm{SE}}_{B,\mathrm{BR}}$ with
$\widehat{\mathrm{ESE}}$.

For each inferential procedure, a two-sided normal-approximation $p$-value was calculated on the log-win-ratio scale. Invalid analyses were retained in the denominator and counted as non-rejections.

\subsection{Simulation results}
\subsubsection{Pooled-resampling results}
\begin{figure*}[!ht]
\centering
\includegraphics[trim=10 55 .5cm 2.6cm, clip=true,
    width=0.9\textwidth,
    keepaspectratio
]{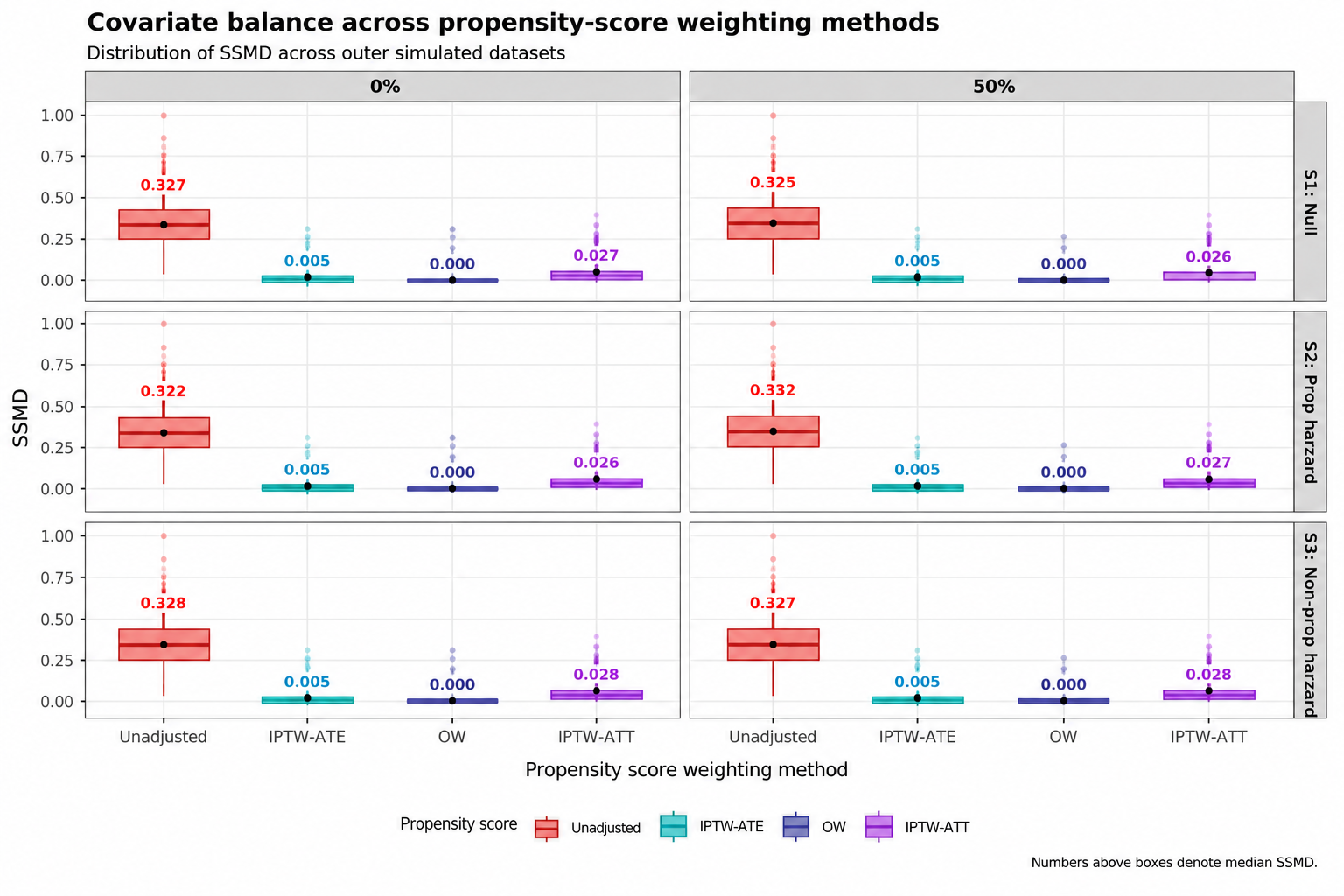}
\caption{
Distribution of the sum of absolute standardized mean differences (SSMD) across propensity-score weighting methods under pooled resampling. Lower values indicate better covariate balance.
}
\label{fig:pooled_ssmd}
\end{figure*}

\begin{figure*}[!h]
\centering
\includegraphics[trim=5 15 .2cm 2.5cm, clip=true,
    width=0.95\textwidth,
    keepaspectratio
]{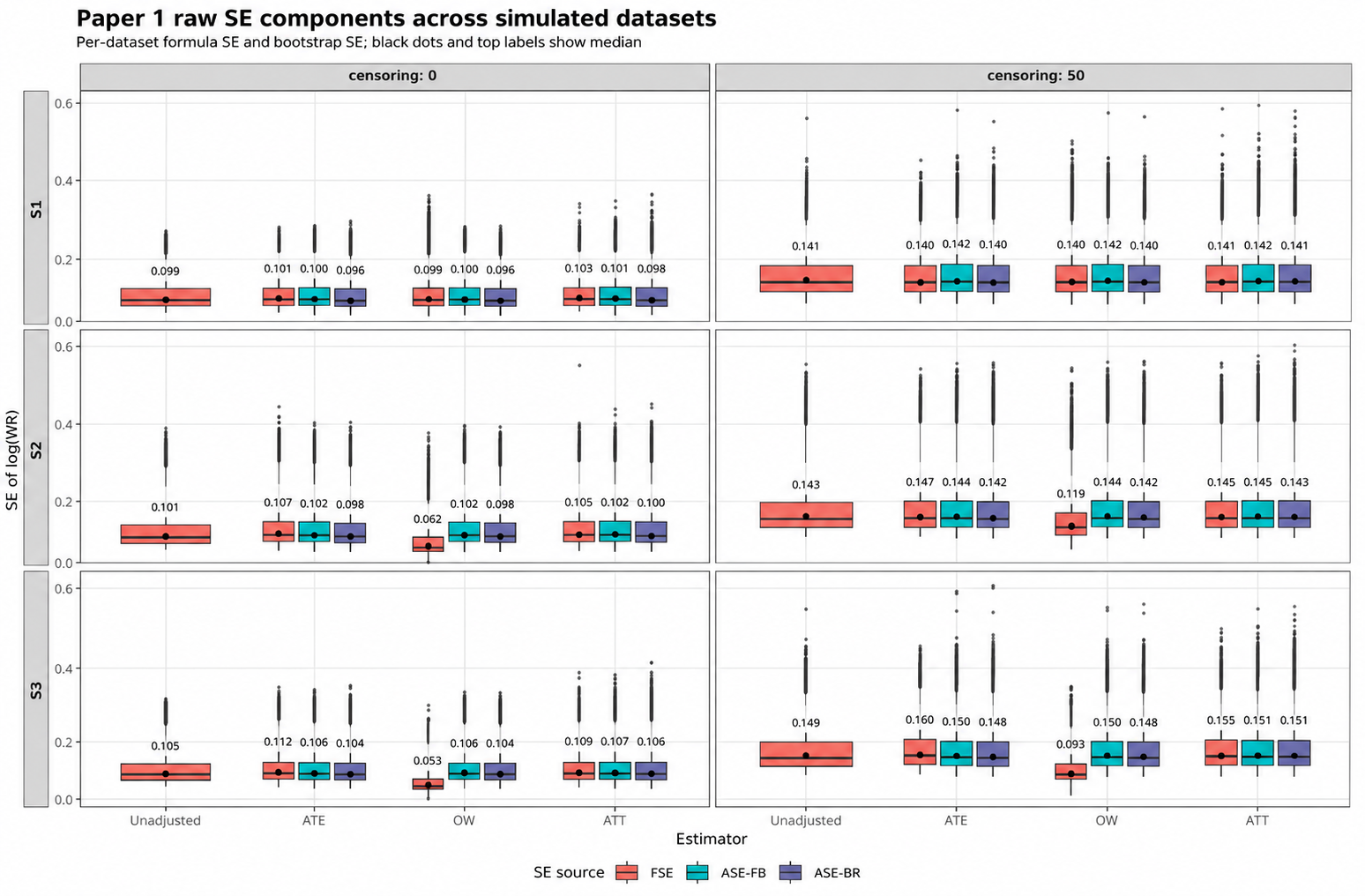}
\caption{
Distributions of standard-error estimates for the log win ratio under pooled resampling. }
\label{fig:pooled_se}
\end{figure*}

Under pooled resampling, subjects were resampled from the full dataset, allowing the numbers of treated and control subjects to vary across bootstrap samples. Figure~\ref{fig:pooled_ssmd} summarizes covariate balance across the propensity-score weighting methods. Tables~\ref{tab:main_pooled_s1}--\ref{tab:main_pooled_s3} report the main results under 0\% and 50\% censoring for Scenarios S1--S3, while Figure~\ref{fig:pooled_se} compares the corresponding standard-error estimates. Complete numerical results under 25\% and 75\% censoring
for Scenarios S1--S3 are reported in
Appendix Table~\ref{tab:app_pooled_s1}.

Across all scenarios, propensity-score weighting substantially reduced covariate imbalance (Figure~\ref{fig:pooled_ssmd}). Overlap weighting (OW) produced the smallest SSMDs, followed by ATE weights, while ATT weighting also substantially improved balance relative to the unadjusted analysis.

\begin{table*}[!hb]%\footnotesize
\centering
\caption{Pooled-resampling results under Scenario S1 at total sample size$N=400$.}
\label{tab:main_pooled_s1}
\scriptsize

\resizebox{\textwidth}{!}{%
\begin{tabular}{llcccccccccccccccc}
\toprule
Censoring &
Estimator &
SSMD &
Median WR &
ESE &
\multicolumn{3}{c}{Average estimated SE} &
\multicolumn{3}{c}{Type I error (\%)} \\
\cmidrule(lr){6-8}
\cmidrule(lr){9-11}
&
&
&
&
&
Formula &
FB &
BR &
Formula &
FB &
BR \\
\midrule
\multirow{4}{*}{0\%}
& Unadjusted & 0.327 & 0.991 & 0.118 & 0.116 & --    & --    & 5.7 & --  & --  \\
& ATE        & 0.005 & 0.998 & 0.114 & 0.117 & 0.117 & 0.113 & 3.8 & 3.8 & 5.1 \\
& OW         & 0.000 & 0.998 & 0.114 & 0.117 & 0.117 & 0.113 & 4.2 & 3.9 & 5.0 \\
& ATT        & 0.027 & 1.003 & 0.115 & 0.118 & 0.118 & 0.115 & 4.3 & 4.3 & 4.7 \\
\addlinespace

\multirow{4}{*}{50\%}
& Unadjusted & 0.325 & 1.000 & 0.161 & 0.164 & --    & --    & 4.9 & --  & --  \\
& ATE        & 0.005 & 1.012 & 0.159 & 0.165 & 0.166 & 0.163 & 4.4 & 4.3 & 4.7 \\
& OW         & 0.000 & 1.012 & 0.159 & 0.165 & 0.166 & 0.163 & 4.6 & 4.5 & 4.7 \\
& ATT        & 0.026 & 1.010 & 0.160 & 0.166 & 0.167 & 0.166 & 4.3 & 3.9 & 4.1 \\

\bottomrule
\end{tabular}%
}

\vspace{0.4em}
\begin{minipage}{0.98\textwidth}
\scriptsize
%\textit{Notes:}
%Results based on 1,000 Monte Carlo datasets and 1,000 bootstrap samples per dataset. 
SSMD = median of the sum of absolute standardized mean differences across $X_1$, $X_2$, and $X_3$. ESE = empirical standard error of the log(WR). Formula refers to analytic inference, with the estimated propensity scores treated as fixed. FB = fixed-propensity score bootstrap inference, and BR = bootstrap inference with the propensity-score model re-estimated in each bootstrap sample. All standard errors are reported on the log-win ratio scale. A dash indicates that the quantity was not applicable.
\end{minipage}

\end{table*}

\begin{table*}%[!ht]\tiny
\centering
\caption{
Pooled-resampling results under Scenario S2 at total sample size
$N=400$.
}
\label{tab:main_pooled_s2}
\scriptsize

\resizebox{\textwidth}{!}{%
\begin{tabular}{llccccccccccccccccccccccccc}
\toprule
Censoring &
Estimator &
SSMD &
Median WR &
ESE &
\multicolumn{3}{c}{Average estimated SE} &
\multicolumn{3}{c}{Empirical power (\%)} \\
\cmidrule(lr){6-8}
\cmidrule(lr){9-11}
&
&
&
&
&
Formula &
FB &
BR &
Formula &
FB &
BR \\
\midrule

\multirow{4}{*}{0\%}
& Unadjusted & 0.322 & 1.527 & 0.118 & 0.118 & --    & --    & 95.1 & --   & --   \\
& ATE        & 0.005 & 1.541 & 0.115 & 0.119 & 0.119 & 0.115 & 96.2 & 96.0 & 96.4 \\
& OW         & 0.000 & 1.538 & 0.115 & 0.119 & 0.119 & 0.116 & 96.2 & 95.9 & 96.3 \\
& ATT        & 0.026 & 1.542 & 0.115 & 0.120 & 0.120 & 0.117 & 96.4 & 96.3 & 96.5 \\
\addlinespace

\multirow{4}{*}{50\%}
& Unadjusted & 0.332 & 1.542 & 0.171 & 0.166 & --    & --    & 74.8 & --   & --   \\
& ATE        & 0.005 & 1.552 & 0.167 & 0.167 & 0.169 & 0.166 & 77.7 & 77.2 & 77.6 \\
& OW         & 0.000 & 1.554 & 0.167 & 0.167 & 0.169 & 0.166 & 77.8 & 77.5 & 77.7 \\
& ATT        & 0.027 & 1.550 & 0.168 & 0.168 & 0.169 & 0.168 & 76.9 & 76.5 & 76.5 \\

\bottomrule
\end{tabular}%
}

\vspace{0.4em}
\begin{minipage}{0.98\textwidth}
\scriptsize
%\textit{Notes:}
%Results are based on 1,000 Monte Carlo datasets and 1,000 bootstrap resamples per dataset.
SSMD, ESE, Formula, FB, and BR are defined as in Table~\ref{tab:main_pooled_s1}.
Empirical power is the percentage of Monte Carlo datasets rejecting the null hypothesis 
$H_0:\mathrm{WR}=1$ at the two-sided 0.05 level.
\end{minipage}

\end{table*}

\begin{table*}[!h]
\centering
\caption{
Pooled-resampling results under Scenario S3 at total sample size
$N=400$.
}
\label{tab:main_pooled_s3}
\scriptsize

\resizebox{\textwidth}{!}{%
\begin{tabular}{llccccccccccccccccccccccc}
\toprule
Censoring &
Estimator &
SSMD &
Median WR &
ESE &
\multicolumn{3}{c}{Average estimated SE} &
\multicolumn{3}{c}{Empirical power (\%)} \\
\cmidrule(lr){6-8}
\cmidrule(lr){9-11}
&
&
&
&
&
Formula &
FB &
BR &
Formula &
FB &
BR \\
\midrule

\multirow{4}{*}{0\%}
& Unadjusted & 0.328 & 1.750 & 0.126 & 0.123 & --    & --    & 99.7 & --   & --   \\
& ATE        & 0.005 & 1.773 & 0.123 & 0.124 & 0.124 & 0.120 & 99.8 & 99.8 & 99.8 \\
& OW         & 0.000 & 1.773 & 0.123 & 0.123 & 0.124 & 0.120 & 99.7 & 99.7 & 99.8 \\
& ATT        & 0.028 & 1.782 & 0.126 & 0.125 & 0.126 & 0.124 & 99.6 & 99.6 & 99.6 \\
\addlinespace

\multirow{4}{*}{50\%}
& Unadjusted & 0.327 & 2.869 & 0.180 & 0.170 & --    & --    & 100.0 & --    & --    \\
& ATE        & 0.005 & 2.920 & 0.179 & 0.171 & 0.172 & 0.169 & 100.0 & 100.0 & 100.0 \\
& OW         & 0.000 & 2.918 & 0.180 & 0.171 & 0.172 & 0.169 & 100.0 & 100.0 & 100.0 \\
& ATT        & 0.028 & 2.924 & 0.181 & 0.172 & 0.174 & 0.172 & 100.0 & 100.0 & 100.0 \\

\bottomrule
\end{tabular}%
}

\vspace{0.4em}
\begin{minipage}{0.98\textwidth}
\scriptsize
%\textit{Notes:}
Definitions are the same as in
Table~\ref{tab:main_pooled_s2}.
%Empirical power is the percentage of Monte Carlo datasets rejecting the null hypothesis 
%$H_0:\mathrm{WR}=1$ at the two-sided 0.05 level.
\end{minipage}
\end{table*}

\begin{figure*}%[!h]
\centering
\includegraphics[trim=10 40 .2cm 2.3cm, clip=true,
    width=0.95\textwidth,
    keepaspectratio
]{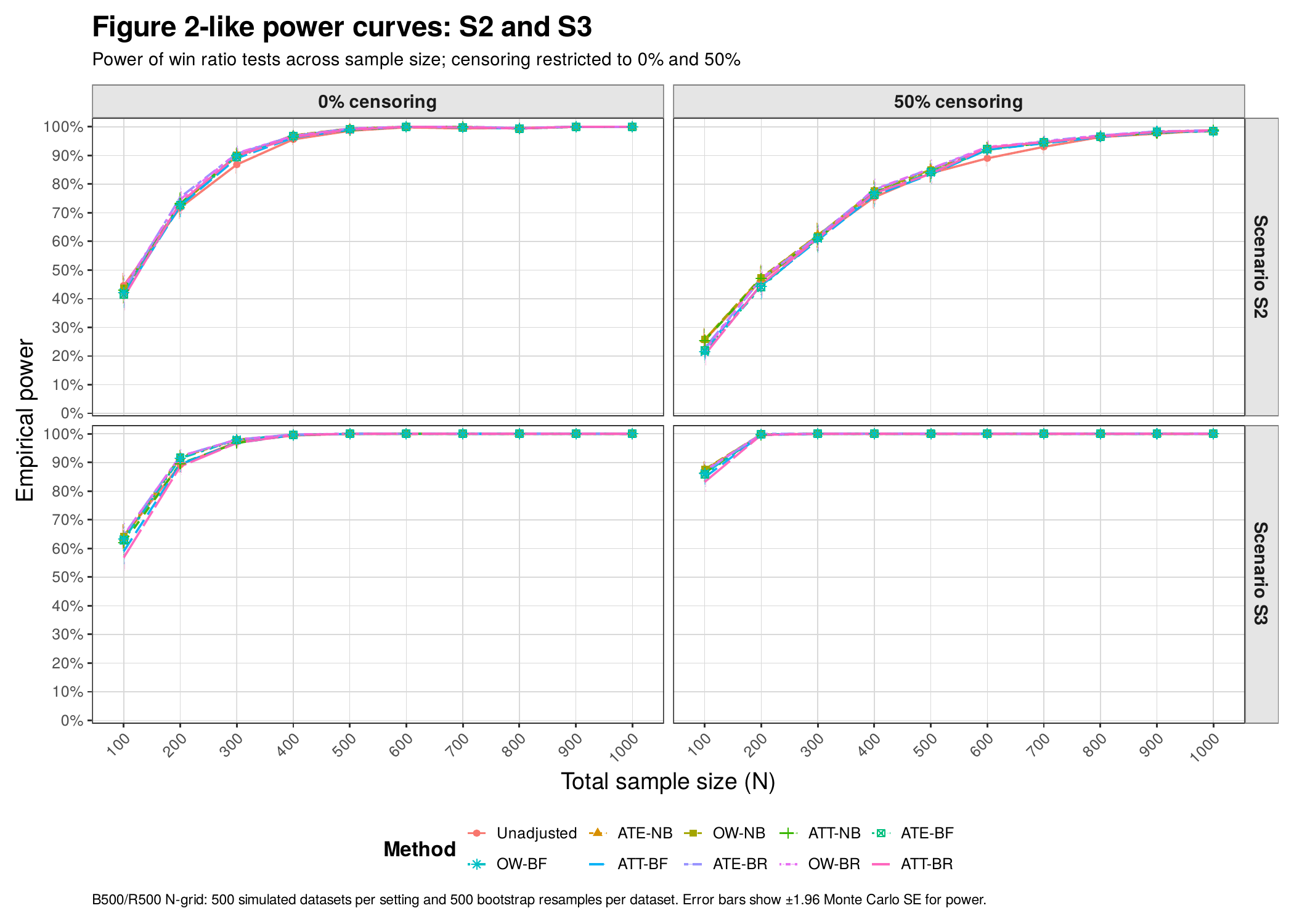}
\begin{minipage}{0.94\textwidth}
\tiny
%\textit{Notes:}
ATE, ATT, and OW: average treatment effect, average treatment effect on the treated, and overlap weights; NB = No bootstrap, using formula-based variance through equation \eqref{eq:wr_formula_variance}; BF = Bootstrap with fixed propensity scores; BR = Bootstrap resampling with propensity scores reestimated
\end{minipage}
\caption{
Empirical power under pooled resampling across different sample sizes.}
\label{fig:pooled_power}
\end{figure*}

Under the null hypothesis of no treatment difference (scenario S1), the median win ratios remained close to one, and the Type I error was generally around the nominal 5\% level under bootstrap resampling (BR), as shown in Table \ref{tab:main_pooled_s1}. Not adjusting for covariates led to anti-conservative results in the absence of censoring, while ignoring the uncertainty due to propensity score estimation or estimating the propensity scores in the original data and then fixing them in each bootstrap sample to estimate the weights increases the variance. Finally, re-estimating the propensity scores in each bootstrap sample moved the Type I error slightly closer to 5\%, although the differences across inference procedures were modest. Results at 25\% and 75\% censoring showed the same overall conclusion, even though some method-specific deviations were observed. Most importantly, there was no systematic Type I error inflation for the bootstrap procedures (Appendix Table~\ref{tab:app_pooled_s1}).

Under scenario S2, the win-ratio estimates were stable across the different weighting methods and were aligned across the different censoring rates. Censoring had mainly an effect on power: empirical power was approximately 96\% without censoring but decreased to approximately 77\% under 50\% censoring (see Table \ref{tab:main_pooled_s2}). The decrease in power was driven by the increase in censoring, as censoring leads to an increase in the number of ties, i.e., an increase in pairwise comparisons where the treatments did not make a difference. The three inference procedures (Formula, BF, and BR) yielded closely aligned rejection rates (i.e., power to reject the null). Again, re-estimating the propensity score generally resulted in slightly smaller standard errors, but the change in power was negligible. As shown in the Appendix, Table~\ref{tab:app_pooled_s1}, both 25\% and 75\% censoring rates confirmed this pattern, with power decreasing to approximately 91\%--93\% and 40\%--44\% respectively, while the differences among the three inference procedures remained small. % full results are reported in Appendix Table~\ref{tab:app_pooled_s2}.

As opposed to scenarios S1 and S2, the weighted win ratios were approximately 1.77 without censoring and 2.92 under 50\% censoring, under S3 (as indicated in Table \ref{tab:main_pooled_s3}). However, with power already close to 100\% without censoring, and reaching 100\% under 50\% censoring, we had limited information to distinguish the inferential procedures through rejection probability alone. The additional censoring settings reinforced this pattern: the weighted win ratios increased to approximately 2.17 at 25\% censoring and 5.08 at 75\% censoring, while the empirical power was already 100\% in both settings (Appendix Table~\ref{tab:app_pooled_s1}).  Besides, the stark contrasts in win ratios observed under 50\% censoring (compared to 0\%) were specific to the nonproportional-hazards data-generating mechanism, which should not be interpreted as evidence that censoring generally increases the point estimate or improves power. %Full numerical results are given in Appendix Table~\ref{tab:app_pooled_s3}. 

Because rejection probabilities alone did not reveal large differences among the inference procedures, standard-error distributions provided a more direct comparison. As shown in Figure~\ref{fig:pooled_se}, formula-based (FSE) and fixed-PS bootstrap (ASE-FB) standard errors were generally similar, whereas re-estimated-PS (ASE-BR) standard errors were usually slightly smaller. The same pattern was clear when power was examined in Figure~\ref{fig:pooled_power}. Across S2 and S3, power increased strongly with sample size, whereas differences among formula-based, fixed-PS, and re-estimated-PS inference were small.

\subsubsection{Within-treatment-group resampling}

As a sensitivity analysis, we also run large-sample simulations using within-treatment-group resampling, in which treated and control subjects were resampled separately while preserving the observed group sizes. The complete set of results is provided in Appendix Figures~\ref{fig:app_within_s1}--\ref{fig:app_within_s3}. The overall conclusions were consistent with those obtained under pooled resampling. Under S1, Type I error was generally controlled but was often somewhat anti-conservative, with rejection rates below the nominal 5\% level in several settings. This pattern was observed for both fixed- and re-estimated-propensity-score procedures and therefore did not indicate a systematic effect of propensity-score re-estimation itself. 

\subsubsection{Small-sample: within-treatment-group resampling}\

For a given sample size $N=n_t+n_c$, the underlying distribution of $(\widehat P_W, \widehat P_L),$ with hinges on the number of pairwise comparisons $N_t\times N_c$. We conducted an additional experiment with $N\in\{10,30,40,50\}$, no censoring, and within-treatment-group resampling to assess numerical stability when both the propensity-score model and weighted win statistic were estimated from limited data. The results are reported in the Appendix Table~\ref{tab:app_smallN_validity}.

\begin{figure*}[!h]
\centering
\includegraphics[trim=10 28 .2cm 2cm, clip=true,
    width=0.90\textwidth,
    keepaspectratio
]{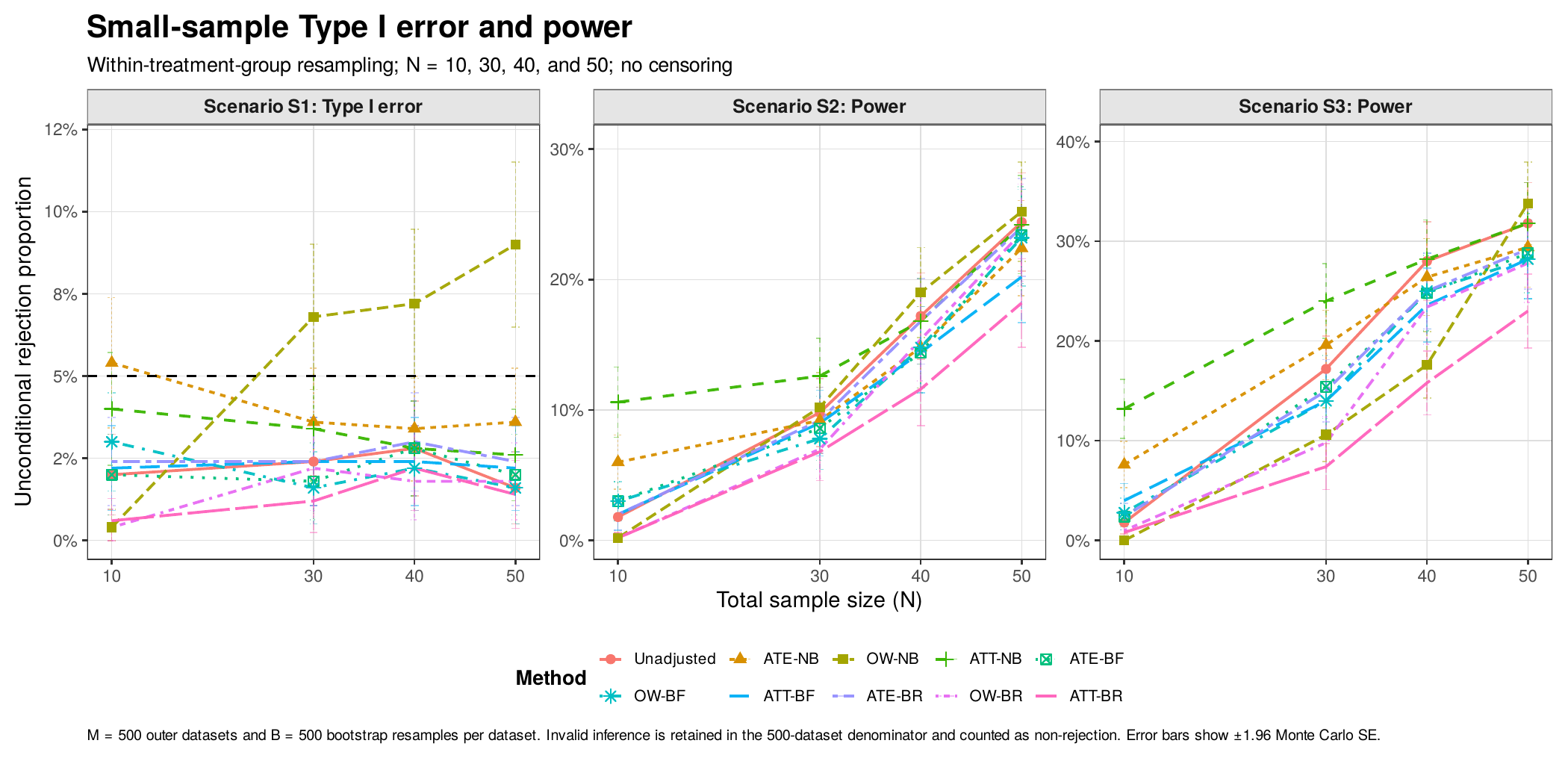}
\caption{
Type I error and power in small-sample experiments under within-treatment-group resampling. }
\label{fig:smallN_rejection}
\end{figure*}
When $N=10$, inferential validity varied substantially across methods, with only approximately 37\%--97\% of datasets yielding valid results. Validity improved markedly by $N=30$: all weighted fixed- and re-estimated-PS bootstrap procedures were valid in every dataset, whereas formula-based overlap weighting remained less stable. 

The corresponding rejection rates are shown in Figure~\ref{fig:smallN_rejection}. Under S1, most bootstrap procedures were conservative, whereas under S2 and S3 the power increased with the sample size but remained modest through $N=50$. Formula-based overlap weighting showed unstable behavior, including elevated Type I error under S1.

Standard-error calibration was also less stable than in the large-sample experiments. Re-estimating the propensity scores did not provide a uniform improvement and sometimes yielded larger standard errors. Overall, numerical validity and standard-error calibration were more consequential here than the distinction between fixed and re-estimated propensity scores.

Under S2 and S3, power increased with sample size but remained modest through $N=50$, no inferential method showed a consistent power advantage. Because the methods differed in validity, higher (unconditional) power cannot be interpreted as stable evidence of superior performance.

Overall, numerical validity and standard-error calibration have more effect on the small-sample datasets than the distinction between fixed and re-estimated propensity scores; propensity-score re-estimation did not consistently improve Type I error, power, or standard-error calibration.

\section{Data applications}
\subsection{UDCA data}
\label{sec:udca_application}

We applied the weighted methods to  a Mayo Clinic double-blind randomized trial to evaluate the effect of ursodeoxycholic acid (UDCA) on patients with primary biliary cholangitis \citep{lindor1994ursodeoxycholic}. The data are available through the \texttt{survival} R package; they include 180 patients, 89 of whom received UDCA and 84 received placebo.   

We estimated the propensity scores using a logistic regression model that included disease stage, log-transformed
serum bilirubin, and baseline risk score.
% \[
% \operatorname{logit}
% \left\{
% e(\mathbf{X}_i)
% \right\}
% =
% \alpha_0
% +
% \alpha_1\operatorname{stage}_i
% +
% \alpha_2\log(\operatorname{bilirubin}_i)
% +
% \alpha_3\operatorname{risk}_i,
% \]
We considered three sets of hierarchical endpoints: (i) death alone; (ii) death followed by liver transplantation; and (iii) death, liver transplantation, histological progression, development of varices, development of ascites, development of encephalopathy, and worsening of symptoms.

%\paragraph{Results.}

\begin{figure*}[!ht]
\centering
\includegraphics[trim=10 10 .2cm 2.0cm, clip=true,
    width=0.8\textwidth,
    keepaspectratio
]{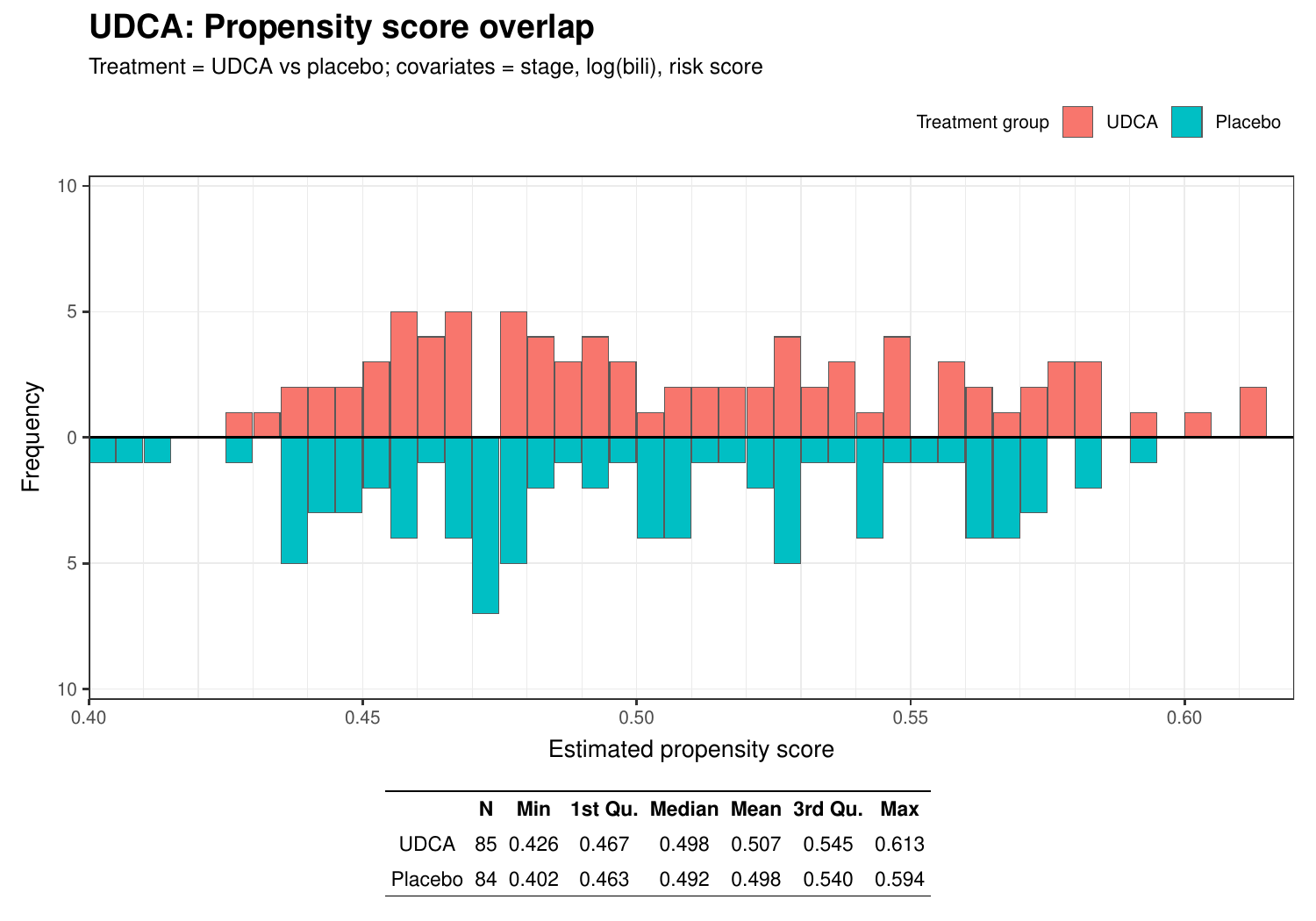}
\caption{
Distribution of the estimated propensity scores in the UDCA
data by treatment group. %The upper histogram represents UDCA and the lower histogram represents placebo.
}
\label{fig:udca_ps_overlap}
\end{figure*}

The estimated propensity scores showed substantial overlap between the UDCA and placebo treatment groups (Figure~\ref{fig:udca_ps_overlap}), and weighting substantially improved covariate balance (not shown). The largest sum of absolute standardized mean differences (SSMD) decreased from 0.209 before weighting to 0.006, 0.000, and 0.014 under ATE, OW, and ATT weighting.

The results, shown in Table \ref{tab:udca_results}, indicate that the estimated win ratio varied with the number of endpoints in the hierarchy. Throughout, the propensity weighting increased the estimated WR. This also had a substantially greater effect on inferential precision than did propensity-score handling (Table~\ref{tab:udca_results}). The death-only and death-and-transplant analyses produced point estimates favoring UDCA but did not reach statistical significance. In contrast, the full seven-endpoint hierarchy yielded win ratios close to 2 and two-sided $p$-values between 0.010 and 0.015.

Within each chosen hierarchy of endpoints, weighting methods produced similar point estimates. Besides, the fixed- and re-estimated-PS bootstrap standard errors were also close. The corresponding bootstrap distributions are shown in Appendix Figure~\ref{fig:app_udca_boot}.

\begin{table*}[!h]
\centering
\caption{UDCA data: Win-ratio estimates and inference.}
\label{tab:udca_results}
\small
\setlength{\tabcolsep}{5pt}
\renewcommand{\arraystretch}{1.08}

\begin{tabular}{llcccccc}
\toprule
\multirow{2}{*}{Endpoint} &
\multirow{2}{*}{Estimator} &
\multirow{2}{*}{WR} &
\multirow{2}{*}{Analytic SE} &
\multicolumn{2}{c}{Fixed-PS bootstrap} &
\multicolumn{2}{c}{Re-estimated-PS bootstrap} \\
\cmidrule(lr){5-6}
\cmidrule(lr){7-8}
&
&
&
&
SE &
$p$-value &
SE &
$p$-value \\
\midrule

\multirow{4}{*}{Death}
& Unadjusted & 1.783 & 0.668 & 0.777 & 0.457 & -- & -- \\
& ATE        & 2.069 & 0.667 & 0.769 & 0.344 & 0.701 & 0.299 \\
& OW         & 2.085 & 0.666 & 0.767 & 0.338 & 0.698 & 0.293 \\
& ATT        & 1.996 & 0.676 & 0.790 & 0.382 & 0.715 & 0.333 \\

\addlinespace[4pt]

\multirow{4}{*}{\makecell[l]{Death or\\transplant}}
& Unadjusted & 1.350 & 0.501 & 0.554 & 0.588 & -- & -- \\
& ATE        & 1.443 & 0.506 & 0.560 & 0.513 & 0.543 & 0.499 \\
& OW         & 1.453 & 0.506 & 0.560 & 0.505 & 0.542 & 0.491 \\
& ATT        & 1.503 & 0.505 & 0.560 & 0.467 & 0.550 & 0.459 \\

\addlinespace[4pt]

\multirow{4}{*}{\makecell[l]{All seven\\endpoints}}
& Unadjusted & 1.956 & 0.265 & 0.269 & 0.013 & -- & -- \\
& ATE        & 1.987 & 0.268 & 0.273 & 0.012 & 0.268 & 0.010 \\
& OW         & 1.994 & 0.268 & 0.272 & 0.011 & 0.267 & 0.010 \\
& ATT        & 1.956 & 0.269 & 0.275 & 0.015 & 0.271 & 0.013 \\

\bottomrule
\end{tabular}

\vspace{0.5em}
\begin{minipage}{0.97\textwidth}
\footnotesize
%\textit{Notes:}
All standard errors were calculated on the log-win-ratio scale. For the unadjusted estimator, the fixed-PS columns contain results from the ordinary pooled nonparametric bootstrap because no propensity score was used. The reported $p$-values are two-sided bootstrap-normal $p$-values for testing $H_0:\log(\mathrm{WR})=0$. A dash indicates that the quantity was not applicable.
\end{minipage}
\end{table*}

\vspace{0.5em}

\subsection{ACTG 175 data}
We also applied the weighting methods to the data from the AIDS Clinical Trials Group Protocol 175 (ACTG 175), which included 2,139 participants \citep{hammer1996trial}. The ACTG 175 trial evaluated the effect of 4 specific treatments (zidovudine monotherapy, zidovudine plus didanosine, zidovudine plus zalcitabine, and didanosine monotherapy) on the outcomes of adults infected with human immunodeficiency virus type 1 (HIV-1), whose baseline CD4 cell counts were between 200 and 500 per cubic millimeter. The dataset is available through the R package \texttt{speff2trial} \citep{juraska2012speff2trial}.

%\textcolor{purple}{For this study, we compared monotherapy (with zidovudine or didanosine) against combination therapy (zidovudine and didanosine  or zidovudine and zalcitabine), with combination therapy defined as active treatment. The hierarchical outcome consisted of event-free time, change in CD4 count from baseline to 5 weeks, and change in CD8 count over the same period. The propensity scores were estimated using the logistic regression model that included five continuous variables (baseline CD4  count, baseline CD8 count, age, weight, and Karnofsky score) as well as seven binary variables (hemophilia, sexual attraction toward the same gender, race, sex, history of intravenous drug use, history of antiretroviral therapy, and symptomatic indicator). The variance estimation used 500 bootstrap replicates.}

The hierarchy of endpoints we considered consists of three endpoints evaluated in the following order: (1) event-free time (i.e., time to a $>50\%$ decline in CD4 count, progression to AIDS, or death); (2) change in CD4 count from baseline to $20\pm5$ weeks; and (3) change in CD8 count over the same period.
% Specifically,
% \[
% \Delta CD4_i
% =
% CD4_{i,20\pm5\text{ wk}}
% -
% CD4_{i,\mathrm{baseline}},
% \]
% and
% \[
% \Delta CD8_i
% =
% CD8_{i,20\pm5\text{ wk}}
% -
% CD8_{i,\mathrm{baseline}}.
% \]
The propensity scores were estimated using a logistic regression model that included age, weight, homosexual activity, history of intravenous drug use, Karnofsky performance score, zidovudine use during the previous 30 days, race, gender, and antiretroviral-treatment history. The treatment history variable was included as a three-level factor. Age, weight, and Karnofsky score were entered using the scaled versions used in the analysis.  The variance estimation used 500 bootstrap replicates.

\begin{figure*}[!ht]
\centering
\includegraphics[trim=10 10 .2cm 2.0cm, clip=true,
    width=0.8\textwidth,
    keepaspectratio
]{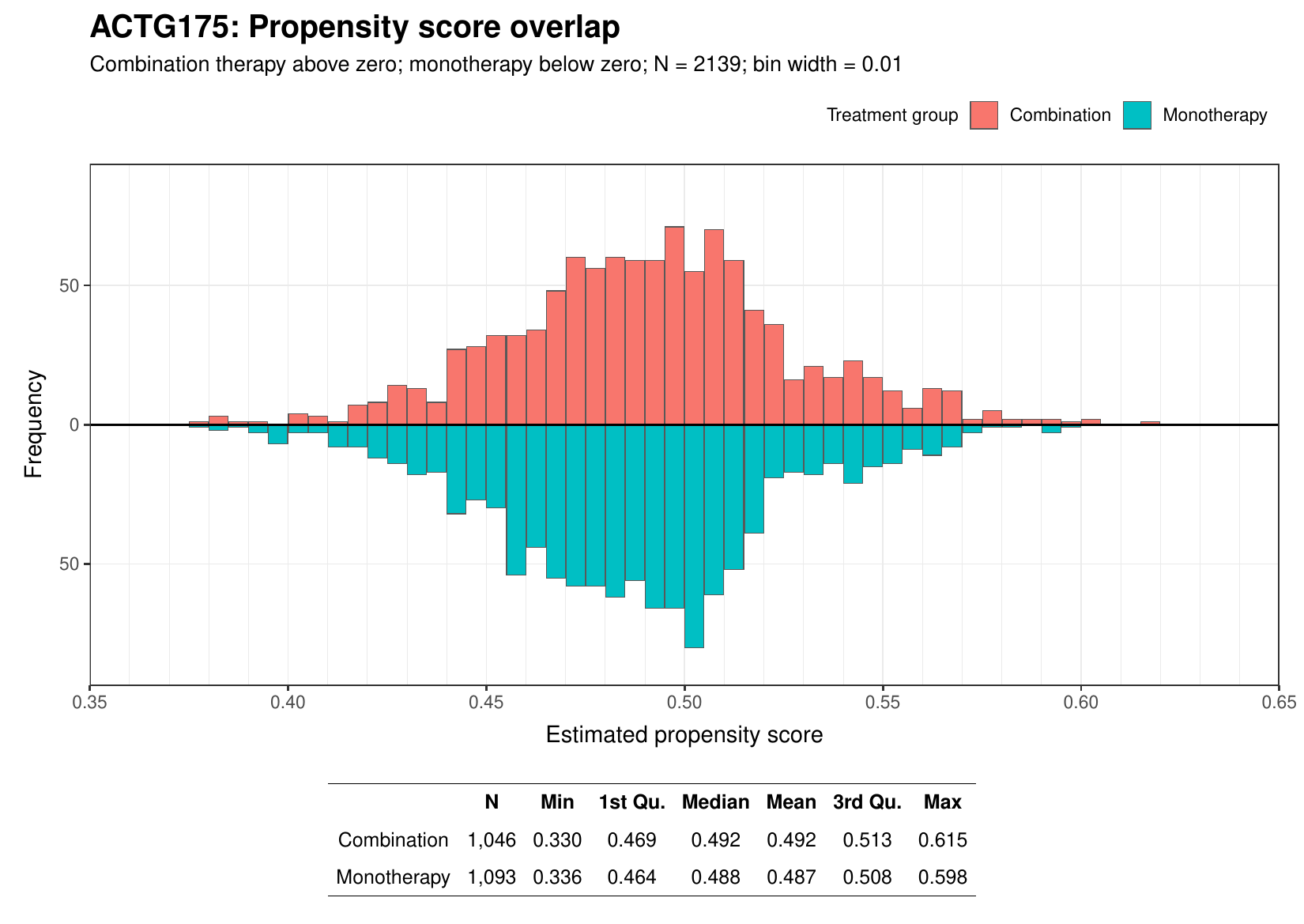}
\caption{
Distribution of the estimated propensity scores in the ACTG175 application by treatment group.%\\{\scriptsize The upper histogram represents combination therapy and the lower histogram represents monotherapy.}
}
\label{fig:actg_ps_overlap}
\end{figure*}

Propensity-score overlap was strong (Figure~\ref{fig:actg_ps_overlap}), and the weighted win ratios ranged from 1.38 to 1.39, which consistently favored combination therapy (Table~\ref{tab:actg175}). The BF and BR standard errors were nearly identical across all weighting methods, indicating little practical effect of propensity-score re-estimation in this application.

The corresponding bootstrap distributions are shown in Appendix Figure~\ref{fig:app_actg_distribution}, approximately 39\% of decisive pairs were resolved by event-free time and 61\% by change in CD4 count, with negligible contribution from CD8. The complete endpoint-specific distributions are provided in Appendix Figure~\ref{fig:app_actg_endpoint}.

\begin{table*}%[!ht]
\centering
\caption{
ACTG175 data: Win-ratio and related variance estimates.
}
\label{tab:actg175}
\small
\setlength{\tabcolsep}{6pt}
\renewcommand{\arraystretch}{1.10}

\begin{tabular}{llcccccc}
\toprule
Weighting &
Inference &
Max $|\mathrm{SMD}|$ &
WR &
SE of $\log(\mathrm{WR})$ &
95\% CI\\
\midrule

None &
Unadjusted &
0.0642 & 1.391 & 0.0501 & (1.261, 1.534)\\

\addlinespace[2pt]

\multirow{3}{*}{ATE}
& NB & 0.0006 & 1.382 & 0.0502 & (1.252, 1.525)\\
& BF& 0.0006 & 1.382 & 0.0444 & (1.267, 1.508)\\
& BR & 0.0006 & 1.382 & 0.0441 & (1.268, 1.507)\\

\addlinespace[2pt]

\multirow{3}{*}{OW}
& NB & 0.0000 & 1.382 & 0.0502 & (1.253, 1.525)\\
& BF& 0.0000 & 1.382 & 0.0444 & (1.267, 1.508)\\
& BR & 0.0000 & 1.382 & 0.0440 & (1.268, 1.507)\\

\addlinespace[2pt]

\multirow{3}{*}{ATT}
& NB & 0.0052 & 1.391 & 0.0504 & (1.260, 1.536)\\
& BF& 0.0052 & 1.391 & 0.0446 & (1.275, 1.518)\\
& BR & 0.0052 & 1.391 & 0.0444 & (1.276, 1.518)\\

\bottomrule
\end{tabular}

\vspace{0.5em}
\begin{minipage}{0.97\textwidth}
\footnotesize
%\textit{Notes:}
Combination therapy was defined as the active treatment and monotherapy as the control. BF and BR used 500 perturbation replicates.
\end{minipage}
\end{table*}

\section{Discussion}
This study examined whether the uncertainty from estimating propensity scores (PSs) needs to be accounted for and propagated into the inference for PS-weighted win statistics. Using average treatment effect (ATE) weights, average treatment effect on the treated (ATT) weights, and overlap weights (OW), our simulation studies showed that the effect of propensity-score (PS) re-estimation was modest across broad simulation settings and scenarios, with or without bootstrap. While formula-based and fixed-PS bootstrap resampling standard errors were often similar, re-estimating propensity scores within each bootstrap sample yielded small changes in standard error under several settings.  However, the re-estimated-PS standard errors were not consistently closer to the empirical standard errors than those obtained by the other variance-estimation procedures. The same pattern was observed under both pooled and within-treatment-group resampling. In contrast, as expected, sample size and censoring had greater effects on inferential performance. The dependence of variance-estimator performance on weighting method and sample size is also consistent with previous studies of propensity-score-weighted estimators \citep{austin2022bootstrap}.

Another important implication of these results is that accounting for PS estimation should not be simply interpreted as adding another positive component to the variance. Because the propensity scores and the weighted win statistic are estimated from the same observations, the corresponding estimation errors may be correlated, which means propagating PS estimation changes both the variance and covariance structure of the final WR estimator. This explains why re-estimated-PS methods frequently produced standard errors that were slightly smaller than those when the original propensity scores were fixed \citep{lok2024estimating}. Therefore, the relevant question becomes whether re-estimating the propensity score leads to better-calibrated inference. In our simulations, such improvement was not uniform across all settings.

The comparison between pooled and within-treatment-group resampling provides a more comprehensive supplementary perspective on this question. Although they have conceptual differences, the two resampling designs led to similar conclusions. Under the null-hypothesis scenario, the Type I error remained generally close to the nominal level under large sample sizes, with no consistent advantage for either fixed- or re-estimated-PS bootstrap inference. Under the alternative scenarios (when the treatment effect is present), the power curves were also closely aligned among 10 different inference methods. In particular, under the proportional-hazards scenario, while increasing censoring significantly reduced power, the distinction between fixing and re-estimating the propensity scores still had little difference. Under the nonproportional-hazards scenario, power increased rapidly and often approached 1 even at relatively small sample sizes. This made the evaluation of different inferential procedures more difficult as the ability to distinguish among these procedures on the basis of rejection probability alone diminished. Taking the comparisons on the corresponding standard errors directly, our findings indicate that the difference in resampling procedures did not alter the main conclusion.

Under the small-sample experiments, we evaluated whether enough valid inference could be obtained. At $N=10$, there were substantial invalid results even though the observations were resampled separately within treatment groups to guarantee the number of both groups in every bootstrap. Nevertheless, as the sample size increased and reached $N = 30$, both bootstrap approaches became markedly more stable, whereas formula-based overlap-weighted inference continued to show poor inference validity in several settings. Furthermore, under small-sample hypothesis tests, standard-error calibration based on weights was also less stable than in larger samples. This instability is consistent with previous evaluations that show that PS-weighted inference can become unreliable in small-sample randomized trials \citep{raad2020evaluation}. In particular, the formula-based overlap-weighted procedure could extremely overestimate or underestimate standard error in small sample sizes. Re-estimating the propensity scores at each bootstrap resample did not act as a remedy. In fact, in some weighting approaches, it produced larger standard errors without a corresponding improvement in Type I error or power. Therefore, in small samples, numerical stability and standard-error calibration became more consequential than either fixing or re-estimating the propensity scores.

The two data applications further examined these conclusions in settings with different outcome structures. In the UDCA analysis, the choice of the set of hierarchical endpoints (with one vs. 2 or more endpoints) had a much larger effect on inferential precision than did PS re-estimation. The analysis based on death alone produced relatively dispersed bootstrap distributions, whereas the hierarchical endpoint that incorporated additional clinically ordered endpoints remarkably increased the number of informative pairwise comparisons and produced more precise inference. However, the fixed- and re-estimated-PS bootstrap standard errors were similar within each of the given endpoints. The application on the ACTG 175, where the PS distribution overlap was strong, shows that weighting produced excellent covariate balance with little loss of effective sample size. The standard errors obtained by fixing or re-estimating the propensity scores were nearly indistinguishable, providing an even clearer example. Moreover, the hierarchical endpoints win decisions were almost driven entirely by the event-free time and by the change in CD4 count; these contributions were stable across weighting methods and bootstrap procedures. Consequently, these real-data applications suggest that, when overlap is adequate and the weighted analysis is numerically well behaved, the choice of the hierarchical endpoints may have a greater influence on win ratio inference than propensity-score re-estimation.

Several limitations should be considered when interpreting these results. First, the treatment-assignment mechanism in our simulations generally produced good PS overlap and the PS model used for analysis was correctly specified. More challenging settings with limited overlap, extreme weights, or PS model mis-specification may exhibit different inferential behavior \citep{zhou2020propensity}. Second, the simulations primarily focused on propensity scores estimated through logistic regression models. This means that regularized models, generalized boosting methods, or other flexible machine-learning estimators may show different resampling behavior, particularly when model fitting introduces tuning or variable-selection uncertainty. Third, although we tried to include as many settings as possible, they cannot represent all possible hierarchical endpoint structures or censoring mechanisms. 

From a practical perspective, our results do not support that re-estimating the propensity score in every bootstrap resample when conducting inference for weighted win ratio is necessary. In moderate to large sample sizes and a well-behaved propensity-score model, fixing the propensity scores often produced inference that was very similar to the one after repeated PS estimations in each bootstrap sample; thus, it can avoid additional computational cost. Furthermore, the results should not be interpreted as justification for ignoring propensity-score estimation uncertainty in all applications, as limited overlap, model mis-specification, complex propensity-score estimators, and very small samples may change the procedures' performance, so it should be evaluated carefully.

Overall, propensity-score re-estimation changed estimated uncertainty in some settings, but did not consistently improve standard-error calibration, Type I error, or power in the settings we studied. Instead, inferential performance was often more strongly determined by sample size, censoring, outcome structure, and numerical stability. Therefore, these findings support viewing propensity-score re-estimation as an inferential choice whose practical importance depends on the data structure, rather than as a requirement for PS-weighted win ratio.

% \textcolor{red}{I, Roland, am done with my first round of edits. Date: 9/08/2026}
% \begin{acknowledgement}
% An acknowledgement may be placed at the end of the article.
% \end{acknowledgement}
\vspace*{1pc}

\noindent {\bf{Conflict of Interest}}

\noindent {\it{The authors have declared no conflict of interest. %(or please state any conflicts of interest)
}}

\clearpage

\appendix

\section*{Appendix}
\setcounter{table}{0}
\setcounter{figure}{0}

\renewcommand{\thetable}{A\arabic{table}}
\renewcommand{\thefigure}{A\arabic{figure}}\renewcommand{\theHtable}{appendix.\arabic{table}}\renewcommand{\theHfigure}{appendix.\arabic{figure}}
\section{Variance formula for the win ratio}
\label{App.sec:variance_formula}
In this section, we provide a heuristic proof of the variance formula \eqref{eq:wr_formula_variance} of the log(WR) provided in the main text.
Consider the notation of Section \ref{sec:wgted_wr_definition}, with $K_{ij}=\displaystyle {w_iw_j}K(\mathbf{Y}_i^t, \mathbf{Y}_j^c)$ 
the win kernel function such that $K(\mathbf{Y}_i^t, \mathbf{Y}_j^c)=1$ if treated patient $i$ wins over control patient $j$ and $K_{ij}=0$ otherwise; $w_i$ and $w_j$  are their respective weights. Similarly, $L_{ij}=w_iw_jL(\mathbf{Y}_i^t, \mathbf{Y}_j^c)$ is the loss kernel function, where $L(\mathbf{Y}_i^t, \mathbf{Y}_j^c)=1$ if patient $i$ losses over patient $j$ and $L_{ij}=0$ otherwise. The estimators of the proportions of wins $P_W$, losses $P_L$, and ties $P_T$ as well as the win ratio $\text{WR}= P_W/P_L$ are given by  
\begin{align}
\widehat P_W &= \displaystyle\frac{1}{N_tN_c}\displaystyle\sum^{n_t}_{i=1}\sum^{n_c}_{j=1}K_{ij}, ~~\widehat P_L = \displaystyle\frac{1}{N_tN_c}\displaystyle\sum^{n_t}_{i=1}\sum^{n_c}_{j=1}L_{ij},~~~\text{ and }  ~~~\widehat P_T = 1- \widehat P_W -\widehat P_L\\
 \widehat \text{WR}  &=  \frac{\widehat P_W}{\widehat P_L},~~\text{ where }~~ N_t=\displaystyle\sum^{n_t}_{i=1}w_i ~~ \text{ and } ~~ N_c=\displaystyle\sum^{n_c}_{j=1}w_j.
\end{align}    
Using the delta method, the large-sample variance of $\widehat \theta=\log(\widehat{\mathrm{WR}})$ is given by (see \cite{wang2025adjusted}),  

\begin{equation}
\widehat{\operatorname{Var}}
(\widehat{\theta})
=
\frac{
\widehat{\operatorname{Var}}(\widehat{P}_{W})
}{
\widehat{P}_{W}^{\,2}
}
+
\frac{
\widehat{\operatorname{Var}}(\widehat{P}_{L})
}{
\widehat{P}_{L}^{\,2}
}
-
2
\frac{
\widehat{\operatorname{Cov}}
(\widehat{P}_{W},\widehat{P}_{L})
}{
\widehat{P}_{W}\widehat{P}_{L}
}.
\label{eq:app_wr_formula_variance}
\end{equation}
% The corresponding formula-based standard error is

% \[
% \widehat{\mathrm{SE}}_{F}
% =
% \left\{
% \widehat{\operatorname{Var}}
% (\widehat{\theta})
% \right\}^{1/2}.
% \]
where 
\begin{eqnarray*}
    \widehat{\operatorname{Var}}(\widehat{P}_{W})=\frac{1}{N_t^2N_c(N_c-1)}\displaystyle\sum^{n_t}_{i=1}\sum^{n_c}_{j=1}\sum^{n_c}_{\substack{
j'=1 \\
j'\neq j
}} \left[K_{ij}-\widehat{P}_{W}\right]\left[K_{ij'}-\widehat{P}_{W}\right] \nonumber\\+ \frac{1}{N_t(N_t-1)N_c^2}\displaystyle\sum^{n_t}_{i=1}\sum^{n_c}_{j=1}\sum^{n_c}_{\substack{
i'=1 \\
i'\neq i
}} \left[K_{ij}-\widehat{P}_{W}\right]\left[K_{i'j}-\widehat{P}_{W}\right]\\
\widehat{\operatorname{Var}}(\widehat{P}_{L})=\frac{1}{N_t^2N_c(N_c-1)}\displaystyle\sum^{n_t}_{i=1}\sum^{n_c}_{j=1}\sum^{n_c}_{\substack{
j'=1 \\
j'\neq j
}} \left[L_{ij}-\widehat{P}_{L}\right]\left[L_{ij'}-\widehat{P}_{L}\right] \nonumber\\+ \frac{1}{N_t(N_t-1)N_c^2}\displaystyle\sum^{n_t}_{i=1}\sum^{n_c}_{j=1}\sum^{n_c}_{\substack{
i'=1 \\
i'\neq i
}} \left[L_{ij}-\widehat{P}_{L}\right]\left[L_{i'j}-\widehat{P}_{L}\right]\\
\widehat{\operatorname{Cov}}(\widehat{P}_{W}, \widehat{P}_{L})=\frac{1}{N_t^2N_c(N_c-1)}\displaystyle\sum^{n_t}_{i=1}\sum^{n_c}_{j=1}\sum^{n_c}_{\substack{
j'=1 \\
j'\neq j
}} \left[K_{ij}-\widehat{P}_{W}\right]\left[L_{ij'}-\widehat{P}_{L}\right] \nonumber\\+ \frac{1}{N_t(N_t-1)N_c^2}\displaystyle\sum^{n_t}_{i=1}\sum^{n_c}_{j=1}\sum^{n_c}_{\substack{
i'=1 \\
i'\neq i
}} \left[K_{ij}-\widehat{P}_{W}\right]\left[L_{i'j}-\widehat{P}_{L}\right]
\end{eqnarray*}
Under the null hypothesis of no treatment difference, we replace $\widehat{P}_{W}$ and  $\widehat{P}_{L}$ in the above formulas by the pooled proportion $\widehat{P}_\text{pool} = (\widehat{P}_{W} + \widehat{P}_{L})/2$.

\section{Additional simulation results}

\label{sec:appendix}

\subsection{Additional pooled-resampling results under 25\% and 75\% censoring}
\label{sec:app_pooled}

%Tables~\ref{tab:app_pooled_s1} below provides the corresponding results under 25\% and 75\% censoring for S1--S3. %These additional settings were used to assess whether the patterns reported in the main text persisted across the complete censoring grid.

% Scenario S1

\begin{table*}[!ht]
\centering
\caption{
Additional pooled-resampling results under scenarios S1, S2, and S3.
}

\label{tab:app_pooled_s1}
\scriptsize
\resizebox{\textwidth}{!}{%
\begin{tabular}{ccccccccccccccccccccccc}
\toprule
&
&
&
&
&
&

\multicolumn{3}{c}{Average estimated SE} &
\multicolumn{3}{c}{Empirical power (\%)} \\
\cmidrule(lr){7-9}
\cmidrule(lr){10-12}
Scenario &
Censoring&
Estimator &
SSMD &
Median WR &
ESE &
Formula &
FB &
BR &
Formula &
FB &
BR \\

\midrule
% Scenario S1
\multirow{8}{*}{S1}&\multirow{4}{*}{25\%}
& Unadjusted & 0.348 & 1.026 & 0.139 & 0.134 & --    & --    & 6.7 & --  & --  \\
&& ATE        & 0.006 & 1.011 & 0.135 & 0.135 & 0.136 & 0.133 & 3.3 & 4.0 & 4.0 \\
&& OW         & 0.000 & 1.010 & 0.135 & 0.134 & 0.136 & 0.133 & 6.7 & 4.0 & 4.3 \\
&& ATT        & 0.029 & 1.006 & 0.135 & 0.136 & 0.137 & 0.135 & 3.3 & 3.0 & 3.3 \\
\addlinespace

&\multirow{4}{*}{75\%}
& Unadjusted & 0.327 & 0.993 & 0.238 & 0.232 & --    & --    & 6.1 & --  & --  \\
&& ATE        & 0.005 & 0.996 & 0.236 & 0.233 & 0.239 & 0.237 & 6.1 & 4.6 & 4.6 \\
&& OW         & 0.000 & 0.994 & 0.237 & 0.234 & 0.239 & 0.237 & 5.2 & 4.9 & 4.9 \\
&& ATT        & 0.028 & 0.993 & 0.237 & 0.234 & 0.240 & 0.240 & 5.8 & 4.6 & 4.6 \\
%\cmidrule(lr){2-12}
\addlinespace
% Scenario S2
\multirow{8}{*}{S2}&\multirow{4}{*}{25\%}
& Unadjusted & 0.341 & 1.564 & 0.134 & 0.136 & --    & --    & 89.7 & --   & --   \\
&& ATE        & 0.005 & 1.573 & 0.130 & 0.137 & 0.138 & 0.135 & 91.8 & 91.5 & 92.7 \\
&& OW         & 0.000 & 1.575 & 0.130 & 0.137 & 0.138 & 0.135 & 90.9 & 91.5 & 92.4 \\
&& ATT        & 0.030 & 1.577 & 0.131 & 0.137 & 0.138 & 0.136 & 91.5 & 91.2 & 91.5 \\

\addlinespace
&\multirow{4}{*}{75\%}

& Unadjusted & 0.334 & 1.502 & 0.237 & 0.236 & --    & --    & 41.9 & --   & --   \\
&& ATE        & 0.005 & 1.533 & 0.237 & 0.238 & 0.242 & 0.240 & 43.5 & 39.5 & 40.7 \\
&& OW         & 0.000 & 1.534 & 0.236 & 0.237 & 0.242 & 0.240 & 43.2 & 39.8 & 40.7 \\
&& ATT        & 0.027 & 1.509 & 0.239 & 0.239 & 0.243 & 0.242 & 42.9 & 40.7 & 39.5 \\
%\cmidrule(lr){2-12}
\addlinespace
% Scenario S3
\multirow{8}{*}{S3}&\multirow{4}{*}{25\%}
& Unadjusted & 0.324 & 2.133 & 0.137 & 0.138 & --    & --    & 100.0 & --    & --    \\
&& ATE        & 0.006 & 2.167 & 0.134 & 0.139 & 0.140 & 0.136 & 100.0 & 100.0 & 100.0 \\
&& OW         & 0.000 & 2.168 & 0.134 & 0.139 & 0.140 & 0.136 & 100.0 & 100.0 & 100.0 \\
&& ATT        & 0.027 & 2.171 & 0.135 & 0.141 & 0.142 & 0.140 & 100.0 & 100.0 & 100.0 \\
\addlinespace
&\multirow{4}{*}{75\%}
& Unadjusted & 0.325 & 5.058 & 0.266 & 0.265 & --    & --    & 100.0 & --    & --    \\
&& ATE        & 0.005 & 5.083 & 0.265 & 0.267 & 0.275 & 0.273 & 100.0 & 100.0 & 100.0 \\
&& OW         & 0.000 & 5.077 & 0.265 & 0.267 & 0.275 & 0.273 & 100.0 & 100.0 & 100.0 \\
&& ATT        & 0.027 & 5.040 & 0.268 & 0.269 & 0.277 & 0.276 & 100.0 & 100.0 & 100.0 \\
\bottomrule
\end{tabular}%

}

\vspace{0.4em}
\begin{minipage}{0.98\textwidth}
\tiny

Results are based on 1,000 Monte Carlo datasets,  1,000 bootstrap samples per dataset, and N = 400. SSMD = median of the sum of absolute standardized mean differences across $X_1$, $X_2$, and $X_3$. ESE = empirical standard error of the log(WR). Empirical power is the percentage of Monte Carlo datasets rejecting $H_0:\mathrm{WR}=1$ at the two-sided 0.05 level. Formula denotes analytic inference with the estimated propensity scores treated as fixed. FB = fixed-propensity-score bootstrap inference, and BR = bootstrap inference with the propensity-score model re-estimated in each bootstrap sample. All standard errors are reported on the log-win-ratio scale. A dash indicates that the quantity was not applicable.

\end{minipage}
\end{table*}

\subsection{Small-sample numerical validity}
\label{sec:app_smallN}
\begin{table*}[!h]
\centering
\caption{
Percentage of Monte Carlo datasets yielding valid inference in the
small-sample experiment.
}
\label{tab:app_smallN_validity}
\scriptsize

\begin{tabular}{lccccccc}
\toprule
Scenario &
$N$ &
Unadjusted &
ATE-Formula &
OW-Formula &
ATT-Formula &
Weighted FB &
Weighted BR \\
\midrule

\multirow{4}{*}{S1}
& 10 & 85.8 & 97.0 & 59.6 & 90.6 & 85.8 & 80.4 \\
& 30 & 100.0 & 100.0 & 88.2 & 100.0 & 100.0 & 100.0 \\
& 40 & 100.0 & 100.0 & 93.4 & 100.0 & 100.0 & 100.0 \\
& 50 & 100.0 & 100.0 & 98.6 & 100.0 & 100.0 & 100.0 \\
\addlinespace

\multirow{4}{*}{S2}
& 10 & 76.6 & 96.0 & 38.8 & 85.2 & 76.6 & 70.2 \\
& 30 & 100.0 & 100.0 & 56.4 & 100.0 & 100.0 & 100.0 \\
& 40 & 100.0 & 100.0 & 60.2 & 100.0 & 100.0 & 100.0 \\
& 50 & 100.0 & 100.0 & 67.0 & 100.0 & 100.0 & 100.0 \\
\addlinespace

\multirow{4}{*}{S3}
& 10 & 74.4 & 94.2 & 36.6 & 81.4 & 74.4 & 70.0 \\
& 30 & 100.0 & 100.0 & 43.6 & 100.0 & 100.0 & 100.0 \\
& 40 & 100.0 & 100.0 & 52.6 & 100.0 & 100.0 & 100.0 \\
& 50 & 100.0 & 100.0 & 61.4 & 100.0 & 100.0 & 100.0 \\

\bottomrule
\end{tabular}

\vspace{0.4em}

\begin{minipage}{0.95\textwidth}
%\footnotesize
\tiny
\textit{Notes:}
Values are percentages based on 500 Monte Carlo datasets per setting.
Formula denotes inference using the analytic variance estimator.
FB and BR denote fixed- and re-estimated-propensity-score bootstrap
inference, respectively.
A valid analysis required the corresponding inferential quantity to
be finite and available.
\end{minipage}

\end{table*}
\clearpage

\begin{figure*}%[!ht]
\centering
\includegraphics[trim=5 25 .2cm 1.3cm, clip=true,
    width=0.92\textwidth,
    keepaspectratio
]{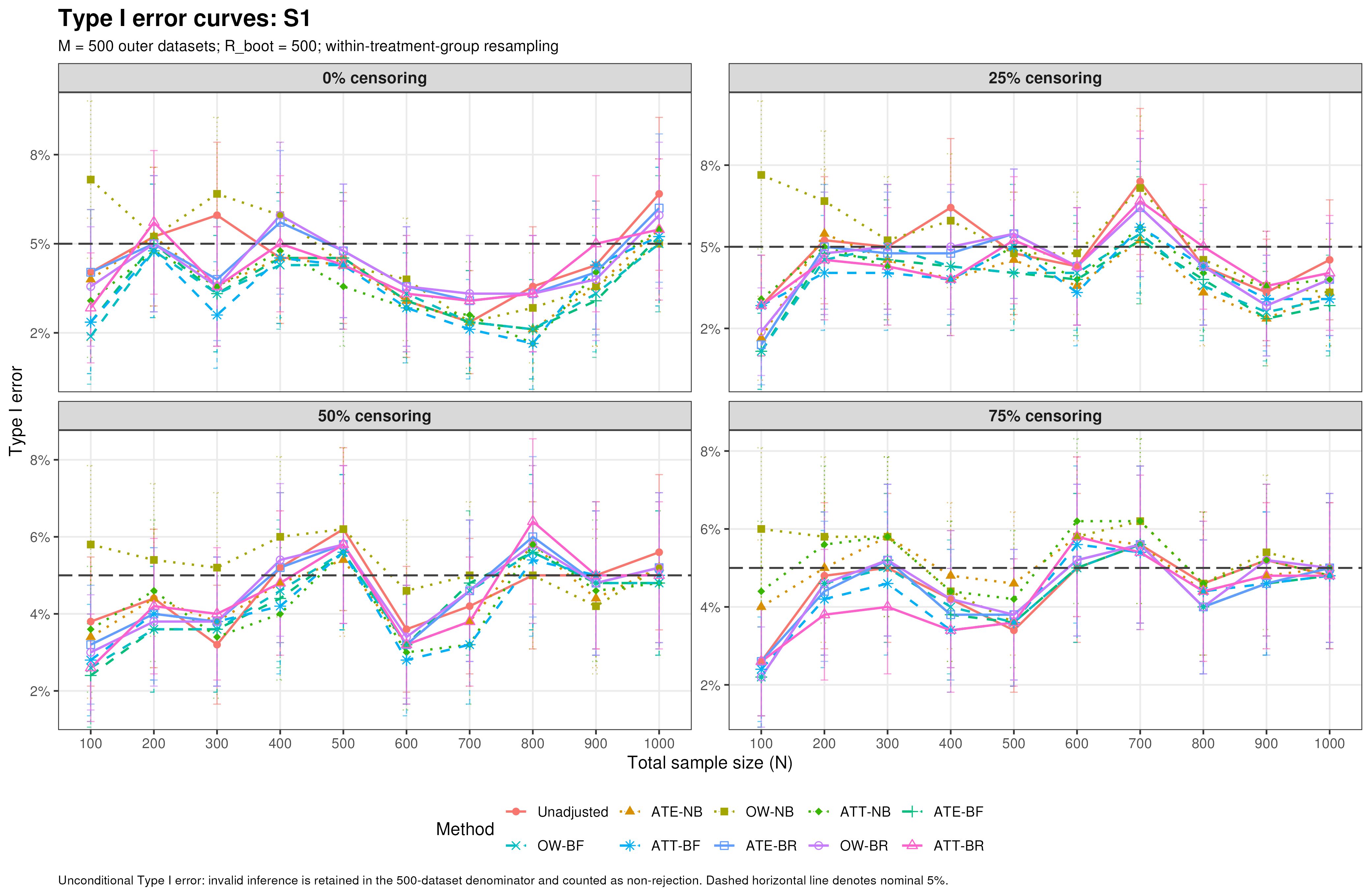}
\caption{
Empirical Type I error under within-treatment-group resampling for
Scenario S1. \\{\scriptsize %Results are shown across total sample sizes from 100 to 1,000 and censoring proportions of 0\%, 25\%, 50\%, and 75\%.
Each setting included 500 Monte Carlo datasets and 500 bootstrap
resamples per dataset. The dashed horizontal line denotes the nominal
5\% level. Invalid analyses were retained in the Monte Carlo
denominator and counted as non-rejections. Error bars show
$\pm1.96$ Monte Carlo standard errors.}
}
\label{fig:app_within_s1}
\end{figure*}

\begin{figure*}%[!ht]
\centering
\includegraphics[trim=5 25 .2cm 1.3cm, clip=true,
    width=0.9\textwidth,
    keepaspectratio
]{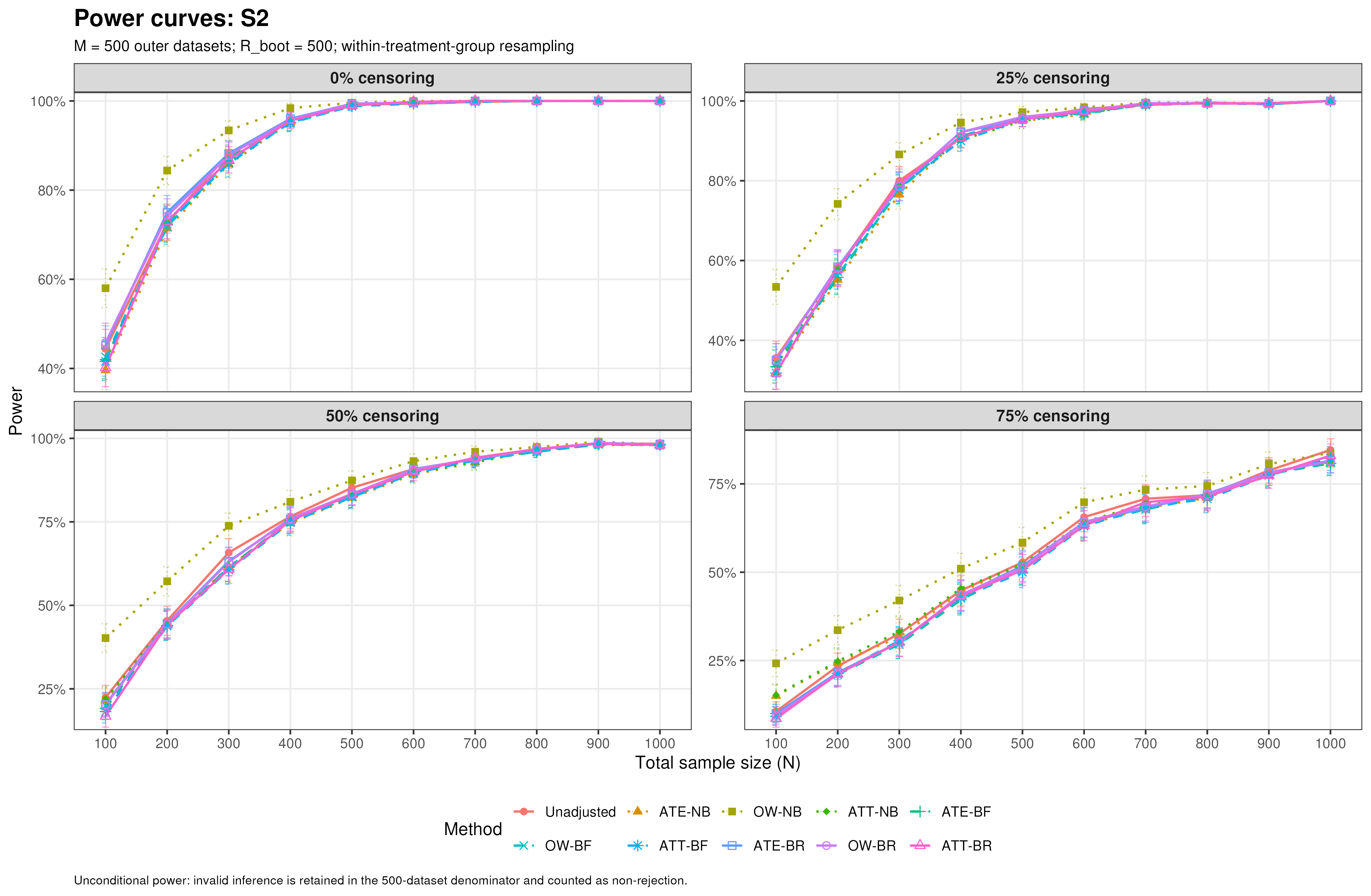}
\caption{
Empirical power under within-treatment-group resampling for Scenario
S2.\\ {\scriptsize %Results are shown across total sample sizes from 100 to 1,000 and censoring proportions of 0\%, 25\%, 50\%, and 75\%.
Each setting included 500 Monte Carlo datasets and 500 bootstrap
resamples per dataset. Invalid analyses were retained in the Monte
Carlo denominator and counted as non-rejections. Error bars show
$\pm1.96$ Monte Carlo standard errors.}
}
\label{fig:app_within_s2}
\end{figure*}

\begin{figure*}[!ht]
\centering
\includegraphics[trim=5 25 .2cm 1.3cm, clip=true,
    width=0.92\textwidth,
    keepaspectratio
]{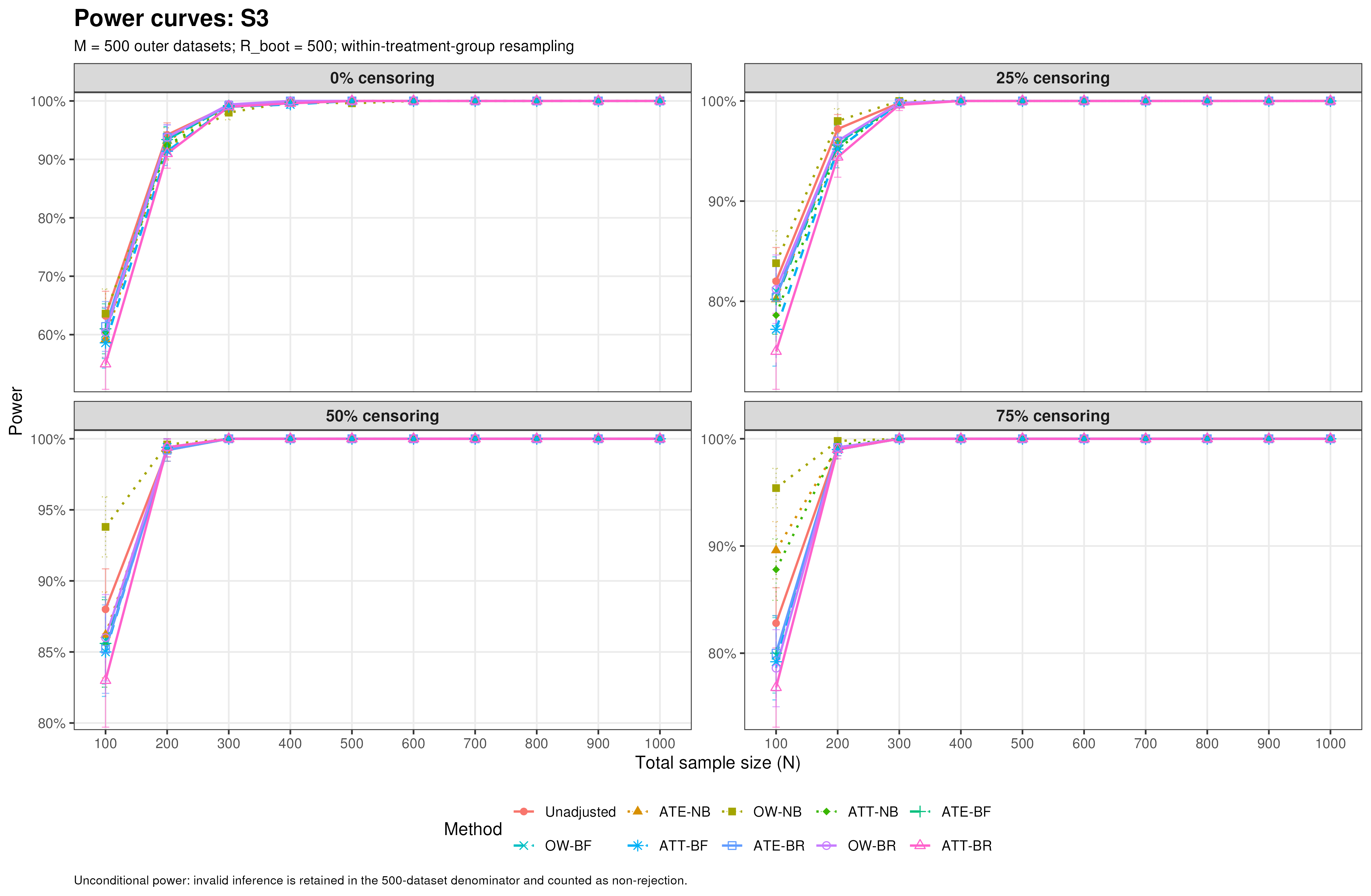}
\caption{
Empirical power under within-treatment-group resampling for Scenario
S3\\ %across total sample sizes from 100 to 1,000 and censoring
%proportions of 0\%, 25\%, 50\%, and 75\%.
{\scriptsize 
Based on 500 Monte Carlo datasets and 500 bootstrap
resamples per dataset. Modus operandi as in  Figure \ref{fig:app_within_s2}
% Invalid analyses were retained in the denominator and counted as
% non-rejections.
% Error bars show $\pm1.96$ Monte Carlo standard errors.
}
}
\label{fig:app_within_s3}
\end{figure*}

The large-sample simulations were repeated using within-treatment-group resampling to assess whether the main findings were sensitive to preserving the observed treatment-group sizes. Figures~\ref{fig:app_within_s1}--\ref{fig:app_within_s3} show the complete Type I error and power curves across sample sizes and censoring proportions.

Across the three scenarios, the within-treatment-group results were qualitatively similar to those obtained under pooled resampling. Under S1, Type I error was generally controlled but was frequently below 5\%, indicating some conservative behavior. Under S2, power decreased substantially as censoring increased and increased with sample size, whereas differences between fixed- and re-estimated-PS bootstrap procedures remained small. Under S3, power approached one rapidly across most settings, leaving little ability to distinguish the inference procedures. Overall, preserving the observed treatment-group sizes did not materially alter the main conclusions.

\clearpage
\section{Additional data-application results}
\label{sec:app_data}

\begin{figure*}[!ht]
\centering
\includegraphics[trim=5 20 .2cm 1.3cm, clip=true,
    width=0.95\textwidth,
    keepaspectratio
]{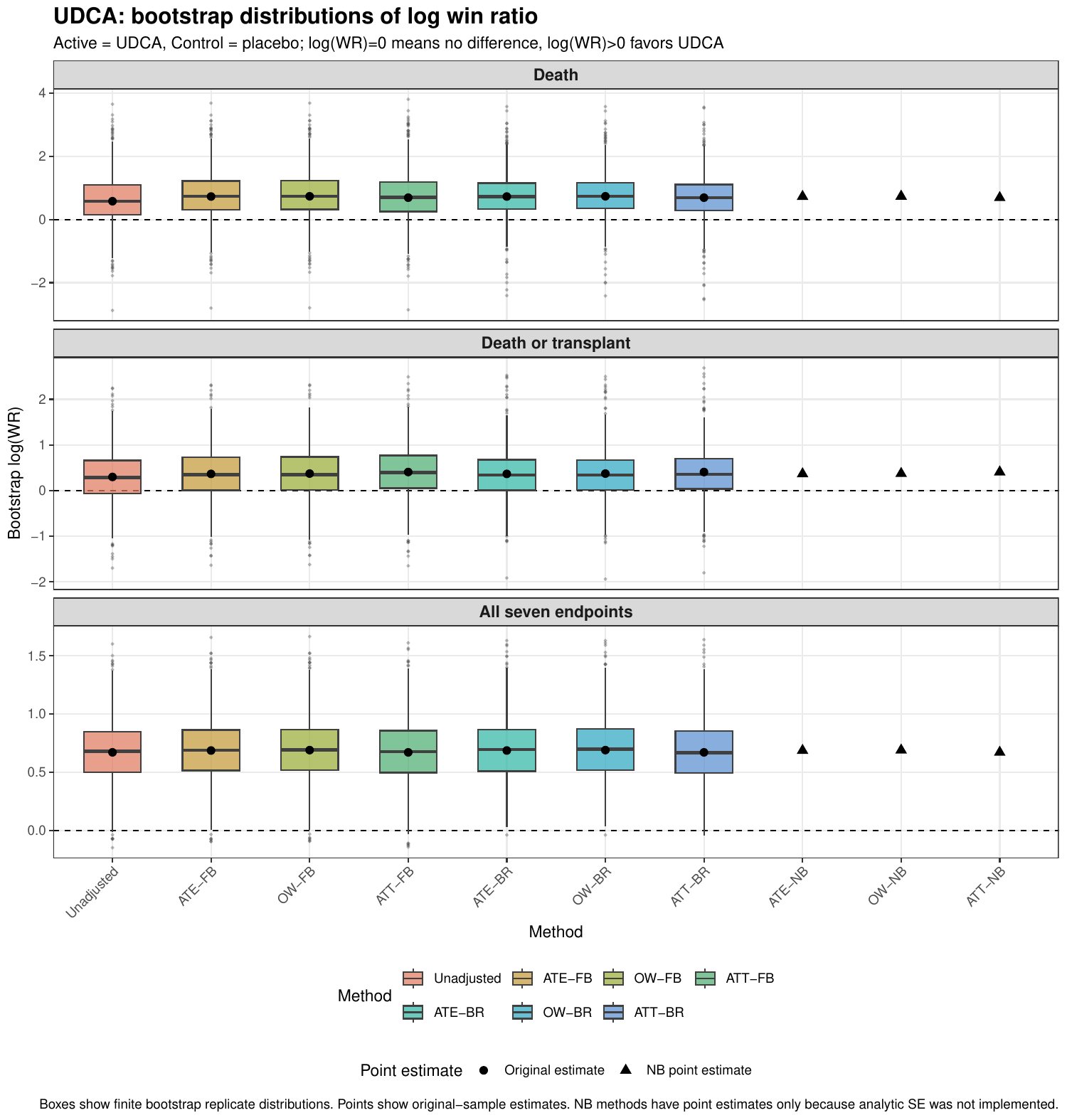}
\caption{
UDCA data: Distributions of the log win ratios using PS weighting\\
{\scriptsize We considered three sets of hierarchical endpoints: death alone, death
followed by liver transplantation, and the full seven-endpoint
hierarchy.
Points are original-sample estimates. Triangles represent point estimates in the absence of adjustment for PS weights (i.e., under NB)
%Within each endpoint definition, the fixed- and re-estimated-propensity-score bootstrap distributions were similar.
}
}
\label{fig:app_udca_boot}
\end{figure*}

\begin{figure*}[!ht]
\centering
\includegraphics[trim=5 15 .2cm 1.5cm, clip=true,
    width=0.95\textwidth,
    keepaspectratio
]{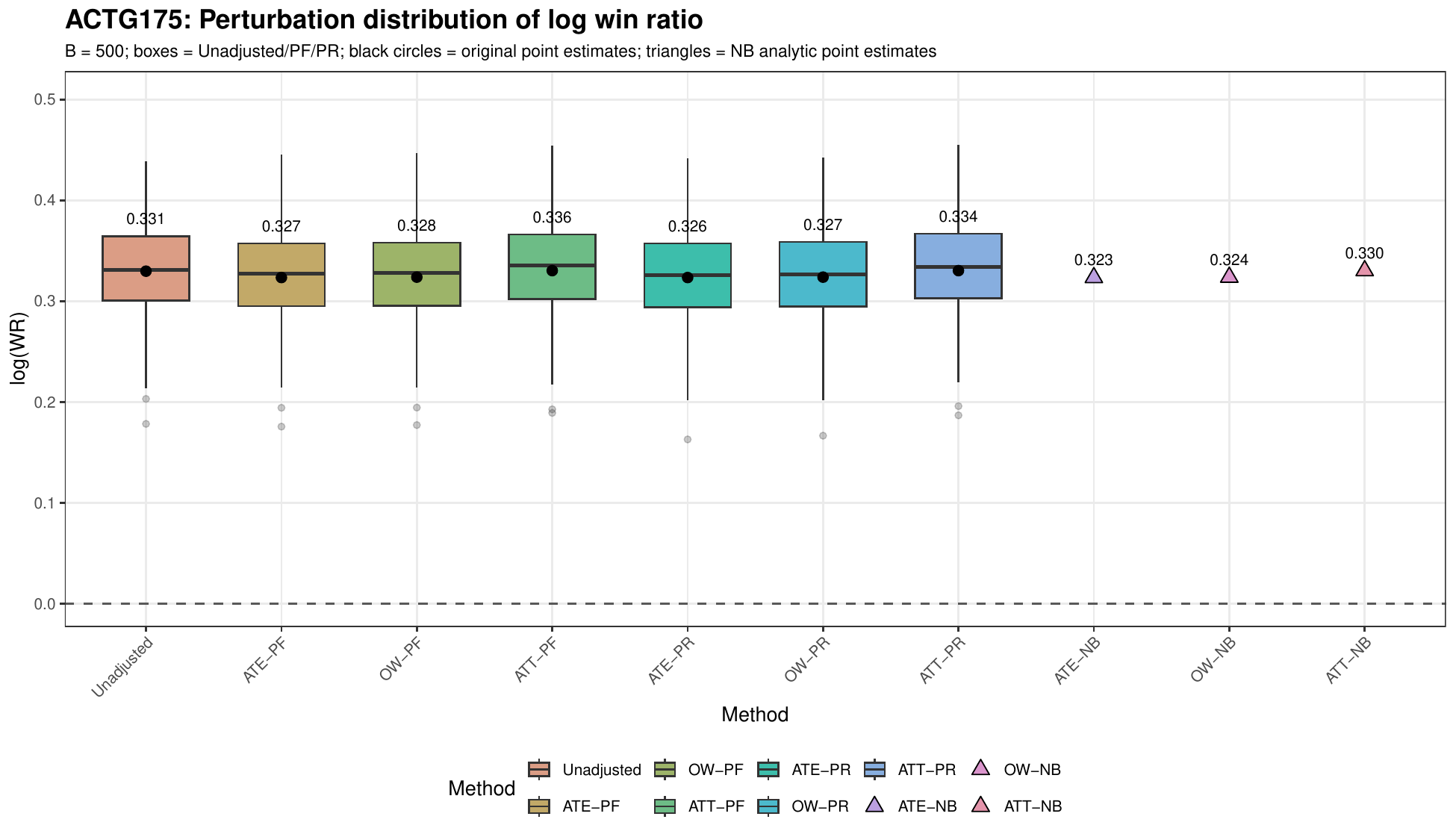}
\caption{
ACTG175 data: Distributions of the log win ratios using PS weighting.\\
{\scriptsize Boxplots show distributions from 500 perturbation replicates under
fixed-propensity-score (PF) and re-estimated-propensity-score (PR)
inference.
Black circles denote original-sample point estimates, and triangles
denote the corresponding analytic estimates without bootstrap.}
}
\label{fig:app_actg_distribution}
\end{figure*}

\begin{figure*}[!ht]
\centering
\includegraphics[trim=5 15 .2cm 1.5cm, clip=true,
    width=0.95\textwidth,
    keepaspectratio
]{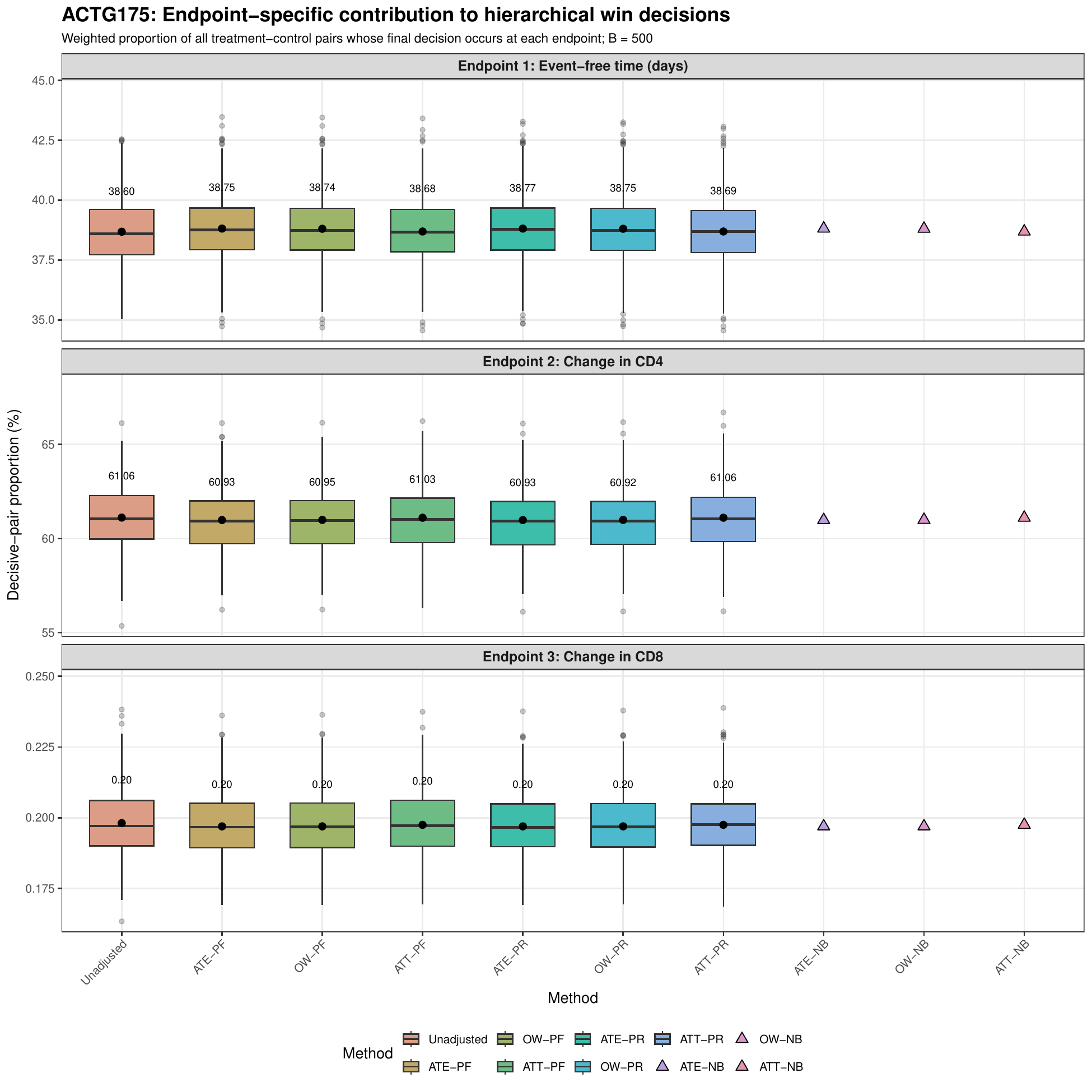}
\caption{
Endpoint-specific contributions to hierarchical win decisions in the
ACTG175 application.
{\scriptsize The panels show the proportions of treatment-control pairs whose
final hierarchical decision was determined by event-free time,
change in CD4 count, and change in CD8 count, respectively.}
}
\label{fig:app_actg_endpoint}
\end{figure*}

\clearpage

\bibliographystyle{biometrical}
\bibliography{WinStat_bibliography}

@article{austin2022bootstrap,
  title={Bootstrap vs asymptotic variance estimation when using propensity score weighting with continuous and binary outcomes},
  author={Austin, Peter C},
  journal={Statistics in Medicine},
  volume={41},
  number={22},
  pages={4426--4443},
  year={2022},
  publisher={Wiley Online Library}
}

@article{li2023treatment,
  title={Treatment bootstrapping: A new approach to quantify uncertainty of average treatment effect estimates},
  author={Li, Jing},
  journal={arXiv preprint arXiv:2310.11683},
  year={2023}
}

@article{limozin2025inference,
  title={Inference procedures in sequential trial emulation with survival outcomes: Comparing confidence intervals based on the sandwich variance estimator, bootstrap and jackknife},
  author={Limozin, Juliette M and Seaman, Shaun R and Su, Li},
  journal={Statistical Methods in Medical Research},
  volume={34},
  number={10},
  pages={2011--2033},
  year={2025},
  publisher={SAGE Publications Sage UK: London, England}
}

@article{morris2022planning,
  title={Planning a method for covariate adjustment in individually randomised trials: a practical guide},
  author={Morris, Tim P and Walker, A Sarah and Williamson, Elizabeth J and White, Ian R},
  journal={Trials},
  volume={23},
  number={1},
  pages={328},
  year={2022},
  publisher={Springer}
}

@article{raad2020evaluation,
  title={An evaluation of inverse probability weighting using the propensity score for baseline covariate adjustment in smaller population randomised controlled trials with a continuous outcome},
  author={Raad, Hanaya and Cornelius, Victoria and Chan, Susan and Williamson, Elizabeth and Cro, Suzie},
  journal={BMC Medical Research Methodology},
  volume={20},
  number={1},
  pages={70},
  year={2020},
  publisher={Springer}
}

@article{redfors2020win,
  title={The win ratio approach for composite endpoints: practical guidance based on previous experience},
  author={Redfors, Bj{\"o}rn and Gregson, John and Crowley, Aaron and McAndrew, Thomas and Ben-Yehuda, Ori and Stone, Gregg W and Pocock, Stuart J},
  journal={European Heart Journal},
  volume={41},
  number={46},
  pages={4391--4399},
  year={2020},
  publisher={Oxford University Press}
}

@article{rejuan2026improving,
  title={Improving Power of the Win Ratio Analysis through Distance-based Weights},
  author={Rejuan Haque, Md and Hyer, Madison and Wei, Lai and Pan, Xueliang and Brock, Guy},
  journal={Statistics in Medicine},
  volume={45},
  number={10-12},
  pages={e70562},
  year={2026},
  publisher={Wiley Online Library}
}

@article{wang2025adjusted,
  title={Adjusted win ratio using the inverse probability of treatment weighting},
  author={Wang, Duolao and Zheng, Sirui and Cui, Ying and He, Nengjie and Chen, Tao and Huang, Bo},
  journal={Journal of biopharmaceutical statistics},
  volume={35},
  number={1},
  pages={21--36},
  year={2025},
  publisher={Taylor \& Francis}
}

@article{zhou2020propensity,
  title={Propensity score weighting under limited overlap and model misspecification},
  author={Zhou, Yunji and Matsouaka, Roland A and Thomas, Laine},
  journal={Statistical methods in medical research},
  volume={29},
  number={12},
  pages={3721--3756},
  year={2020},
  publisher={SAGE Publications Sage UK: London, England}
}

@article{lindor1994ursodeoxycholic,
  title={Ursodeoxycholic acid in the treatment of primary biliary cirrhosis},
  author={Lindor, Keith D and Dickson, E Rolland and Baldus, William P and Jorgensen, Roberta A and Ludwig, Jurgen and Murtaugh, Paul A and Harrison, Jay M and Wiesner, Russell H and Anderson, Monte L and Lange, Stephen M and others},
  journal={Gastroenterology},
  volume={106},
  number={5},
  pages={1284--1290},
  year={1994},
  publisher={Elsevier}
}

@article{matsouaka2022robust,
  title={Robust statistical inference for matched win statistics},
  author={Matsouaka, Roland A},
  journal={Statistical Methods in Medical Research},
  volume={31},
  number={8},
  pages={1423--1438},
  year={2022},
  publisher={SAGE Publications Sage UK: London, England}
}

@article{lok2024estimating,
  title={How estimating nuisance parameters can reduce the variance (with consistent variance estimation)},
  author={Lok, Judith J},
  journal={Statistics in medicine},
  volume={43},
  number={23},
  pages={4456--4480},
  year={2024},
  publisher={Wiley Online Library}
}

@article{pocock2012win,
	title={The win ratio: a new approach to the analysis of composite endpoints in clinical trials based on clinical priorities},
	author={Pocock, Stuart J and Ariti, Cono A and Collier, Timothy J and Wang, Duolao},
	journal={European heart journal},
	volume={33},
	number={2},
	pages={176--182},
	year={2012},
	publisher={Oxford University Press}
}

@article{gregson2025hierarchical,
  title={Hierarchical Composite Outcomes and Win Ratio Methods in Cardiovascular Trials: A Review and Consequent Guidance},
  author={Gregson, John and Taylor, Dylan and Owen, Ruth and Collier, Tim and J. Cohen, David and Pocock, Stuart},
  journal={Circulation},
  volume={151},
  number={22},
  pages={1606--1619},
  year={2025},
  publisher={Lippincott Williams \& Wilkins Hagerstown, MD}
}

@article{bernier2026does,
  title={What does it mean to win? Interpreting hierarchical kidney outcomes in hypertension trials},
  author={Bernier-Jean, Am{\'e}lie},
  journal={Kidney International},
  volume={110},
  number={1},
  pages={35--38},
  year={2026},
  publisher={Elsevier}
}

@article{shen2014inverse,
  title={Inverse probability weighting for covariate adjustment in randomized studies},
  author={Shen, Changyu and Li, Xiaochun and Li, Lingling},
  journal={Statistics in medicine},
  volume={33},
  number={4},
  pages={555--568},
  year={2014},
  publisher={Wiley Online Library}
}

@article{kahan2014risks,
  title={The risks and rewards of covariate adjustment in randomized trials: an assessment of 12 outcomes from 8 studies},
  author={Kahan, Brennan C and Jairath, Vipul and Dor{\'e}, Caroline J and Morris, Tim P},
  journal={Trials},
  volume={15},
  number={1},
  pages={139},
  year={2014},
  publisher={Springer}
}

@article{tackney2023comparison,
  title={A comparison of covariate adjustment approaches under model misspecification in individually randomized trials},
  author={Tackney, Mia S and Morris, Tim and White, Ian and Leyrat, Clemence and Diaz-Ordaz, Karla and Williamson, Elizabeth},
  journal={Trials},
  volume={24},
  number={1},
  pages={14},
  year={2023},
  publisher={Springer}
}

@article{van2024covariate,
  title={Covariate adjustment in randomized controlled trials: General concepts and practical considerations},
  author={Van Lancker, Kelly and Bretz, Frank and Dukes, Oliver},
  journal={Clinical Trials},
  volume={21},
  number={4},
  pages={399--411},
  year={2024},
  publisher={SAGE Publications Sage UK: London, England}
}

@article{gao2024does,
  title={When does adjusting covariate under randomization help? A comparative study on current practices},
  author={Gao, Ying and Liu, Yi and Matsouaka, Roland},
  journal={BMC Medical Research Methodology},
  volume={24},
  number={1},
  pages={250},
  year={2024},
  publisher={Springer}
}

@article{williamson2014variance,
  title={Variance reduction in randomised trials by inverse probability weighting using the propensity score},
  author={Williamson, Elizabeth J and Forbes, Andrew and White, Ian R},
  journal={Statistics in medicine},
  volume={33},
  number={5},
  pages={721--737},
  year={2014},
  publisher={Wiley Online Library}
}

@article{hammer1996trial,
  title={A trial comparing nucleoside monotherapy with combination therapy in HIV-infected adults with CD4 cell counts from 200 to 500 per cubic millimeter},
  author={Hammer, Scott M and Katzenstein, David A and Hughes, Michael D and Gundacker, Holly and Schooley, Robert T and Haubrich, Richard H and Henry, W Keith and Lederman, Michael M and Phair, John P and Niu, Manette and others},
  journal={New England Journal of Medicine},
  volume={335},
  number={15},
  pages={1081--1090},
  year={1996},
  publisher={Mass Medical Soc}
}

@article{juraska2012speff2trial,
  title={speff2trial: Semiparametric efficient estimation for a two-sample treatment effect},
  author={Juraska, Michal and Gilbert, Peter B and Lu, Xiaomin and Zhang, Min and Davidian, Marie and Tsiatis, Anastasios A},
  journal={R package version},
  volume={1},
  number={4},
  year={2012}
}

\phantom{aaaa}
\end{document}